\documentclass[10pt,twocolumn,letterpaper]{article}
\usepackage[pagenumbers]{cvpr}
\usepackage{microtype}
\usepackage{mathtools}
\usepackage{array}
\usepackage{tabularx}
\newcommand{\rothead}[1]{\rotatebox{90}{#1}}
\newcommand{\twohead}[2]{\begin{tabular}[b]{@{}c@{}}#1\\#2\end{tabular}}
\usepackage{enumitem}
\usepackage{colortbl}
\usepackage{algorithm}
\usepackage{algpseudocode}
\graphicspath{{figures/}}
\definecolor{cvprblue}{rgb}{0.21,0.49,0.74}
\definecolor{oursrow}{gray}{0.92}
\usepackage[pagebackref,breaklinks,colorlinks,allcolors=cvprblue]{hyperref}
\def\confName{CVPR}
\def\confYear{2027}
\newcommand{\method}{StripeAttn\xspace}

\newcommand{\upar}{\ensuremath{\uparrow}}
\newcommand{\downar}{\ensuremath{\downarrow}}

\newcommand{\smallhead}[1]{\noindent\textbf{#1}\enspace}
\newcolumntype{L}[1]{>{\raggedright\arraybackslash}p{#1}}
\newcolumntype{R}[1]{>{\raggedleft\arraybackslash}p{#1}}
\newcolumntype{C}[1]{>{\centering\arraybackslash}p{#1}}

\title{StripeAttn: Continuous Temporal Stripes for Training-Free Sparse Attention in Joint Audio-Video Generation}
\author{Qirui Chen$^{*}$\quad
Lunjie Zhu$^{*}$\quad
Yumeng Zhang\quad
Jun Zhang$^{\dagger}$\\
The Hong Kong University of Science and Technology\\
{\small $^{*}$Equal contribution.\quad$^{\dagger}$Corresponding author.}
}

\begin{document}
\setcounter{topnumber}{1}
\maketitle
\begin{abstract}
    Joint audio-video diffusion transformers have achieved remarkable generation quality, but they suffer from high computational costs. In particular, attention consumes 66\% of the denoising time in MiniMax-H3. Since video tokens form over 98\% of the sequence, their computation dominates this cost. Existing sparse attention methods overlook the role of audio in joint generation, while current joint audio-video acceleration techniques require expensive additional training. Through empirical analysis, we reveal a clear spatial pattern: when attending to distant frames, a video token concentrates its attention primarily on its own spatial stripe. Motivated by this insight, we introduce StripeAttn, a training-free sparse attention for joint audio-video generation that keeps text and audio attention exact and sparsifies only the attention among video tokens. Specifically, StripeAttn achieves this through three core designs: (i) continuous temporal stripes combined with a local window to preserve local motion and maintain audio-video consistency across frames; (ii) a multimodal routing module that utilizes text, audio, and video queries to retrieve semantically aligned video blocks to provide additional spatial contexts; and (iii) a zero-copy Paged FlashAttention-3 execution that directly accesses scattered keys, translating theoretical sparsity into actual wall-clock speedup. We evaluate StripeAttn on MiniMax-H3 across every denoising step. StripeAttn outperforms all competing methods with a $1.767\times$ end-to-end speedup. Furthermore, it maintains high generation quality across benchmarks, yielding the lowest KVD and FAD and the best TV-IB, CLIP, and CLAP while preserving its audio-visual synchrony on JavisBench-mini. Crucially, it improves 12 of 16 dimensions on VBench, raising the Total score from 80.74\% to 82.21\%.
\end{abstract}
\section{Introduction}
\label{sec:intro}

Diffusion transformers (DiTs)~\cite{dit} have remarkably advanced video generation~\cite{sora,hunyuanvideo,wan,seedance1}, driving a paradigm shift towards joint audio-video synthesis, represented by Veo~3~\cite{veo3} and Sora~2~\cite{sora2}.
Joint audio-video generation requires modeling complex cross-modal dependencies, and existing approaches generally fall into two architectural categories.
Dual-branch models, such as MM-Diffusion~\cite{mmdiffusion}, Ovi~\cite{ovi}, LTX-2~\cite{ltx2}, Seedance 1.5 pro~\cite{seedance15}, and MOVA~\cite{mova}, denoise audio and video in separate branches while exchanging information through cross-modal attention, whereas single-stream diffusion transformers, such as MiniMax-H3~\cite{minimaxh3}, jointly process text, audio, and video tokens within a unified transformer.

However, both architectures suffer from a severe computational bottleneck, since dense attention scales quadratically with the massive video sequence.
Our profiling of MiniMax-H3 reveals that attention accounts for 66\% of the total denoising runtime.
Consequently, exploring efficient sparse attention methods has become a compelling yet challenging direction for practical joint audio-video generation.

\begin{figure}[t]
    \centering
    \includegraphics[width=0.95\columnwidth]{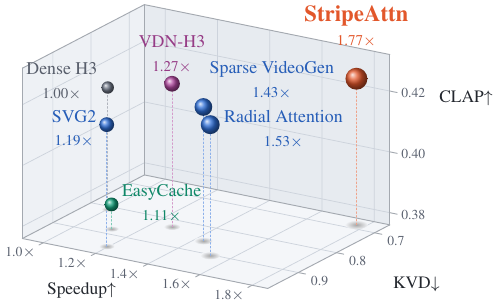}
    \caption{\textbf{Performance comparison of different acceleration methods on MiniMax-H3.} We benchmark the end-to-end generation speedup against video quality (KVD$\downarrow$) and audio-text consistency (CLAP$\uparrow$). \method establishes the Pareto frontier, outperforming all competing methods by achieving a $1.767\times$ speedup while simultaneously yielding the lowest KVD and highest CLAP.}
    \label{fig:pareto}
\end{figure}

Effective attention acceleration for joint audio-video generation should account for the distinct computational and semantic roles of different modalities. 
Taking MiniMax-H3 as an example, a 10-second clip contains over 72K video tokens but only about 800 audio tokens. Video tokens therefore account for over 98\% of the token sequence and dominate the attention computation, making video-to-video attention a primary target for sparsification.
A direct approach is to apply existing sparse attention methods from video diffusion~\cite{svg,sta,radial,svg2}. However, these methods primarily rely on visual features and overlook the role of audio in shaping visual content. 
Meanwhile, joint acceleration methods like VDN-H3~\cite{vdn_h3} require expensive training and approximate all modalities uniformly, overlooking the relatively higher semantic densities from audio.

\begin{figure}[t]
    \centering
    \includegraphics{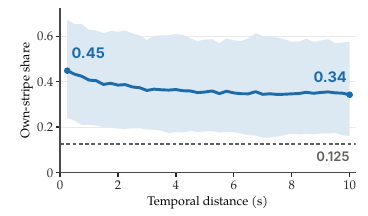}
    \caption{\textbf{Distant attention concentrates on the query's own stripe.} In Dense H3, the share of attention allocated to a distant frame's own spatial stripe remains significantly above the uniform baseline (dashed line) throughout the whole clip. The shaded band indicates the 10th to 90th percentile range.}
    \label{fig:stripe_probe}
\end{figure}

\begin{figure}[t]
  \centering
  \includegraphics[width=\columnwidth]{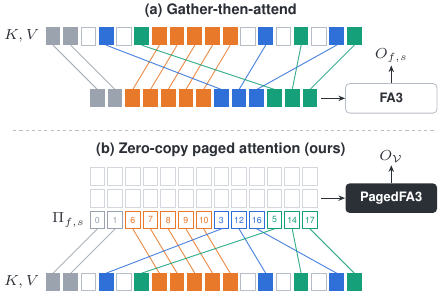}
  \caption{\textbf{Illustration of the system implementation.} (a) Gather-then-attend physically copies scattered tokens into a contiguous buffer. (b) \method constructs a single-token paged cache from original tensors, enabling direct execution over scattered key tokens via paged FlashAttention-3 (PagedFA3) without memory copying.}
  \label{fig:zero_copy}
\end{figure}

To better guide the design of our attention acceleration strategy, we empirically analyze the attention patterns of Dense H3, the original MiniMax-H3 with full attention, and identify an insightful spatial structure.
As shown in Fig.~\ref{fig:stripe_probe}, when attending to distant frames, a video token's attention is primarily concentrated on a spatial stripe that is aligned with the same image rows across all frames.
Inspired by this, we introduce \textbf{\method}, a training-free sparse attention mechanism for joint audio-video generation.
\method keeps text and audio attention exact and sparsifies only video-to-video attention while preserving generation quality through three complementary designs. 
First, to exploit the concentrated spatial attention pattern, we propose \textit{continuous temporal stripes}, where each video query attends to an aligned horizontal stripe across frames, preserving long-range temporal dependencies.
A local window covering neighboring full frames is also added to preserve short-range motion consistency.
Second, since continuous temporal stripes lock the same spatial rows across frames and thus restrict the spatial receptive field, we propose a \textit{multimodal routing module}, which utilizes text, audio, and video queries to dynamically retrieve semantically aligned video blocks, supplying crucial spatial context without extra forward passes. 
Finally, a zero-copy Paged FlashAttention-3 execution~\cite{flash3,pagedattention} treats each token as an independent page and directly accesses scattered keys without copying data (Fig.~\ref{fig:zero_copy}), translating theoretical sparsity into actual wall-clock speedup.

We evaluate \method on the single-stream diffusion transformer MiniMax-H3 across every denoising step. \method outperforms all competing methods with a $1.767\times$ end-to-end speedup, as shown in  Fig.~\ref{fig:pareto}. 
Furthermore, it maintains generation quality across benchmarks, yielding the lowest Kernel Video Distance (KVD) and Fr\'{e}chet Audio Distance (FAD) and the best text-video ImageBind similarity (TV-IB), Contrastive Language-Image Pretraining (CLIP) score, and Contrastive Language-Audio Pretraining (CLAP) score while preserving audio-visual synchrony on JavisBench-mini. On VBench, it improves 12 of 16 dimensions, raising the Total score from 80.74\% to 82.21\%. In summary, our main contributions are as follows:

\begin{itemize}[leftmargin=*,itemsep=1pt,topsep=2pt]
    \item We propose \textit{continuous temporal stripes} to accelerate joint audio-video generation.
    Motivated by our empirical observation that video tokens predominantly attend to their own aligned spatial stripes across distant frames, the proposed scheme exploits this structure to reduce redundant attention computation while preserving long-range temporal dependencies.
    A local window with full neighboring frames is also included to help preserve motion consistency and audio-visual synchrony.
    \item We further propose a \textit{multimodal routing module}, which leverages semantically aligned text and audio queries to recover the potential spatial context omitted by continuous temporal stripes, thereby compensating for their restricted spatial receptive field.
    The proposed multimodal routing enables dynamic and efficient selection of additional spatial regions without requiring extra forward passes.
    \item We design a zero-copy Paged FlashAttention-3 execution that treats each token as an independent page. By directly accessing scattered keys, this mechanism translates theoretical sparsity into actual wall-clock speedup.
    \item Extensive experiments on MiniMax-H3 show that \method achieves the highest end-to-end speedup while maintaining generation quality and audio-visual synchrony on JavisBench-mini and VBench. These results demonstrate that \method delivers practical efficiency benefits.
\end{itemize}

\begin{figure*}[t]
    \centering
    \includegraphics[width=\textwidth]{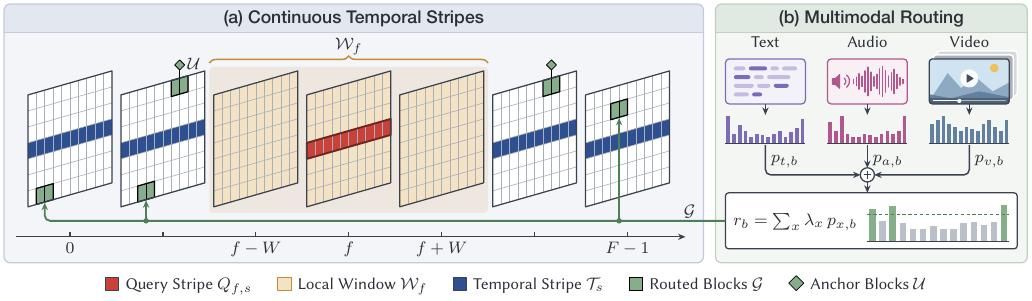}
    \caption{\textbf{Overview of \method framework.} (a) Continuous temporal stripes. Each query stripe attends to cross-modal tokens, neighboring frames via local window $\mathcal{W}_f$, and its own horizontal rows across frames via temporal stripe $\mathcal{T}_s$. (b) Multimodal routing. Text, audio, and block-mean video queries score video blocks $r_b$. The top-ranked blocks along with evenly spaced anchors $\mathcal{U}$ form the routed blocks $\mathcal{G}$ to supply additional spatial context.}
    \label{fig:method}
\end{figure*}

\section{Related Work}
\label{sec:related_work}

\smallhead{Training-free acceleration for video generation.} Video and audio-video diffusion transformers~\cite{sora,cogvideox,hunyuanvideo,wan,ltxvideo,moviegen,pyramidflow,minimaxh3} process very long sequences of tokens, and calculating attention takes up most of their time. There are three main ways to speed this up.
The first way keeps all attention connections but makes the math cheaper. Exact IO-aware kernels~\cite{flash1,flash2,flash3} reduce memory traffic without changing the final output. Quantization methods~\cite{sageattn,viditq,svdquant,deltaquant,quantvideogen} lower the precision of numbers, and FourTune~\cite{fourtune} even fine-tunes models in 4-bit.
The second way computes less of the attention map. Factorized models separate space and time~\cite{axial,timesformer,vivit}. Sparse video methods restrict what tokens can see. Some use fixed rules, like hardware tiles~\cite{sta} or spatial windows that shrink over time~\cite{radial}. Others adapt to the video by grouping similar tokens or finding specific patterns on the fly~\cite{svg,svg2}. To run these sparse patterns, many methods have to rearrange tokens in memory or write custom code~\cite{svg,svg2,radial}. Some variants mix sparse and linear attention~\cite{sla,sla2} or use dynamic masks~\cite{spargeattn2}, but they require extra fine-tuning. In language models, researchers handle long texts using sliding windows with a few fixed attention sinks~\cite{streamingllm}, and use PagedAttention~\cite{pagedattention} to store data flexibly without copying it.
Finally, the third way is step caching. These methods save time by reusing old features from previous denoising steps~\cite{deepcache} or skipping the network entirely and using cached outputs~\cite{teacache,easycache}. Other methods speed things up but require extra training, such as OmniForcing~\cite{omniforcing}, which turns a joint generator into a streaming model, and VDN-H3~\cite{vdn_h3}, which trains a hybrid checkpoint.

\smallhead{Joint audio-video generation and evaluation.} Cascaded pipelines generate video first and add sound later using a separate model, like a text-to-audio~\cite{foleycrafter} or a dedicated audio model~\cite{moviegen}. Joint models, instead, process both streams together in one network. These architectures synchronize the two modalities using hierarchical priors~\cite{javisdit} or by putting all tokens into a single transformer~\cite{minimaxh3}. Many recent models keep separate audio and video branches and exchange information through cross-modal attention~\cite{mmdiffusion,ovi,ltx2,seedance15}, or stitch pretrained video and audio experts together~\cite{universe1}.
Recent models such as Veo~3~\cite{veo3}, Sora~2~\cite{sora2}, and MOVA~\cite{mova} generate high-quality video with synchronized sound.
To evaluate these models, distribution metrics measure how closely the generated video~\cite{fvd} or audio~\cite{fad} matches real data, while standard benchmarks score video quality across specific dimensions~\cite{vbench,evalcrafter}. VideoReward~\cite{videoreward} trained on human preferences scores visual quality, motion quality, and text alignment. For joint evaluation, JavisBench~\cite{javisdit} measures audio-visual quality and consistency. Besides, SyncNet~\cite{syncnet} and Synchformer~\cite{synchformer} directly check synchrony using lip-sync confidence and audio-visual offsets.

\section{Method}
\label{sec:method}

In this section, we introduce \method, a training-free sparse attention mechanism for joint audio-video generation that is temporally continuous and spatially restricted. 
Following the observation in Sec.~\ref{sec:intro} that computation concentrates on video tokens while short audio and text tokens provide global semantic guidance, \method keeps cross-modal connections exact, sparsifies only video-to-video attention, and uses audio and text to fill in missing spatial context.

\method consists of three core designs, as illustrated in Figs.~\ref{fig:method} and~\ref{fig:zero_copy}: (1) Sec.~\ref{sec:method_stripes} introduces continuous temporal stripes to reduce attention computation while preserving long-range temporal dependencies and motion continuity; (2) Sec.~\ref{sec:method_routing} describes multimodal routing, where audio, text, and video queries jointly select relevant video blocks for spatial context retrieval; and (3) Sec.~\ref{sec:method_execution} details a zero-copy Paged FlashAttention-3 execution to compute exact attention without copying data. Finally, Algorithm~\ref{alg:stripeattn} summarizes the complete sparse attention procedure.

\begin{algorithm}[t]
\caption{One \method attention call}
\label{alg:stripeattn}
\begin{algorithmic}[1]
\Require $Q$, $K$, $V$ of one layer, cached position rows $\Pi^{\mathrm{pos}}_{f,s}$, budget ratio $\rho$, anchor fraction $\alpha$, weights $\lambda_x$
\Ensure attention output $O$ in the original token order
\State $O_{\mathcal P}\gets\operatorname{Attn}(Q_{\mathcal P},\Omega)$ \Comment{text and audio queries}
\Statex \textit{Multimodal routing, Sec.~\ref{sec:method_routing}}
\ForAll{routing blocks $b$ and heads $h$}
  \State $\bar k_{b,h},\bar q_{b,h}\gets$ mean video key and query of block $b$
\EndFor
\ForAll{modalities $x\in\{a,t,v\}$}
  \State compute $p_{x,b}$ for every block $b$ \Comment{Eq.~\eqref{eq:modality_scores}}
\EndFor
\State $r_b\gets\sum_x\lambda_x\,p_{x,b}$ \Comment{Eq.~\eqref{eq:routing_scores}}
\State $m\gets\lfloor\rho B\rfloor$, $\mathcal U\gets$ set of $\lceil\alpha m\rceil$ evenly spaced blocks
\State $\mathcal G\gets$ token indices of $\mathcal U$ and the top $m-|\mathcal U|$ other blocks
\Statex \textit{Key sets and system implementation, Secs.~\ref{sec:method_stripes} and~\ref{sec:method_execution}}
\ForAll{query stripes $(f,s)$ in parallel}
  \State $\Pi_{f,s}\gets\Pi^{\mathrm{pos}}_{f,s}$ \Comment{$\mathcal P\cup\mathcal W_f\cup\mathcal T_s$}
  \State append indices in $\mathcal G$ not in $\Pi_{f,s}$ \Comment{Eq.~\eqref{eq:key_set}}
\EndFor
\State view $K$, $V$ as a paged cache with one token per page
\State $O_{\mathcal V}\gets\operatorname{PagedFA3}(Q_{\mathcal V},K,V,\Pi)$ \Comment{Eq.~\eqref{eq:selected_attention}}
\State \Return $O_{\mathcal P}$ and $O_{\mathcal V}$ in the original token order
\end{algorithmic}
\end{algorithm}

\subsection{Task Formulation and Mechanism Justification}
\label{sec:method_prelim}

In a single-stream audio-video diffusion transformer, each layer processes a unified token sequence consisting of a short prefix of text and audio tokens, followed by video tokens organized into $F$ latent frames.
Formally, let $\mathcal{P}$ denote the indices of the text and audio tokens, and $\mathcal{V}$ the indices of video tokens, with $\mathcal{V}_f$, for $f=0,\ldots,F-1$, being the tokens of latent frame $f$.
Given a query $Q$ and a selected index subset $\mathcal{I} \subseteq \Omega$ ($\Omega = \mathcal{P} \cup \mathcal{V}$), which specifies the token positions providing keys and values for attention, the corresponding attention is calculated as follows:
\begin{equation}
\operatorname{Attn}(Q,\mathcal{I})=\operatorname{softmax}\big(QK_{\mathcal{I}}^{\top}/\sqrt{d}\,\big)\,V_{\mathcal{I}},
\label{eq:attn}
\end{equation}
where $K_{\mathcal{I}}$ and $V_{\mathcal{I}}$ are the keys and values at indices $\mathcal{I}$, and $d$ is the query/key dimension per attention head.

Standard dense attention evaluates Eq.~\eqref{eq:attn} with $\mathcal{I}=\Omega$ for every query, incurring substantial computational cost, particularly for long video sequences.
To accelerate inference, our \method introduces attention sparsity through thoughtful selection of attention context tokens.
We apply \method to a pre-trained model without changing any weights.
Specifically, we retain dense attention $\operatorname{Attn}(Q_{\mathcal{P}},\Omega)$ for the short text and audio queries $Q_{\mathcal{P}}$ to keep cross-modal guidance, while assigning a much smaller key-index set than $\Omega$ to each video query $Q_{\mathcal{V}}$.
This design preserves bidirectional cross-modal interactions while concentrating sparsification on video-to-video attention.
However, despite its potential for sparsification, video-to-video attention is crucial for temporal coherence, and over-sparsification can disrupt long-range temporal dependencies, as discussed in Remark~1.

\begin{figure}[t]
  \centering
  \includegraphics[width=\columnwidth]{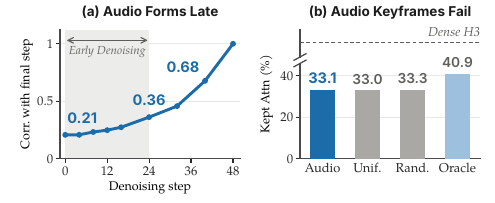}
  \caption{\textbf{Audio as a signal for frame selection.} (a) The correlation between audio temporal structure and its final form stays low throughout the early denoising steps (gray), making it unable to guide early frame selection.
  (b) Keyframes chosen by audio keep no more distant attention than uniform or random ones.}
  \label{fig:audio_probe}
\end{figure}

\smallhead{Remark 1: Video-side temporal anchoring.}
Video-side attention maintains long-range temporal connections more effectively than audio-guided frame selection.
This is supported by our empirical analysis of audio temporal structure.
Distant frames are latent frames more than four frames away from the query frame.
As shown in Fig.~\ref{fig:audio_probe}a, early denoising audio correlates weakly with its final temporal structure.
Moreover, keyframes selected by audio retain no more distant video attention than uniform or random selection, as shown in Fig.~\ref{fig:audio_probe}b.
Furthermore, restricting distant attention to a subset of frames weakens synchrony even when these frames are uniformly spaced.
Temporal subsampling, which reads stripes from only uniformly spaced keyframes beyond four latent frames, recovers 90\% of the motion-quality gap between the w/o stripe variant in Table~\ref{tab:ablation_support} and Dense H3 but only 50\% of the DeSync gap, against 79\% for continuous temporal stripes. For details, please refer to Appendix~\ref{supp:coverage}.
These findings support establishing persistent temporal connections through video-side attention across all frames rather than relying solely on audio to select distant frames.

\begin{table*}[t]
\centering
\caption{\textbf{Main results on JavisBench-mini.} \method is the fastest of all competing methods at $1.767\times$ end to end, achieves the lowest KVD and FAD and the best TV-IB, CLIP, and CLAP, and preserves audio quality. Bold and underline mark the best and second-best results, excluding Dense H3. Time is the mean end-to-end time in seconds. AV denotes audio-visual, FVD is the Fr\'{e}chet Video Distance, TA-IB and AV-IB are the text-audio and audio-video ImageBind similarities, AVHScore is the Audio-Visual Harmony Score, and DeSync is the audio-visual desynchronization predicted by Synchformer~\cite{synchformer}. $\uparrow$ means higher is better, and $\downarrow$ means lower is better.}
\label{tab:main}
\footnotesize
\setlength{\tabcolsep}{2.04pt}
\begin{tabular}{l*{14}{c}}
\toprule
& \multicolumn{5}{c}{AV quality} & \multicolumn{4}{c}{Text consistency} & \multicolumn{2}{c}{AV consistency} & \multicolumn{2}{c}{AV synchrony} & \\
\cmidrule(lr){2-6}\cmidrule(lr){7-10}\cmidrule(lr){11-12}\cmidrule(lr){13-14}
Method & FVD\downar & KVD\downar & FAD\downar & Motion\upar & Audio\upar & TV-IB\upar & TA-IB\upar & CLIP\upar & CLAP\upar & AV-IB\upar & AVHScore\upar & JavisScore\upar & DeSync\downar & Time\downar \\
\midrule
Dense H3 & 496.24 & 0.811 & 5.766 & 0.804 & 5.393 & 0.273 & 0.147 & 0.318 & 0.416 & 0.245 & 0.225 & 0.200 & 0.595 & 216.60 \\
Sparse VideoGen~\cite{svg} & \underline{489.90} & 0.855 & 5.717 & 0.782 & 5.364 & \underline{0.276} & 0.150 & \underline{0.319} & 0.420 & \underline{0.246} & \underline{0.226} & 0.199 & 0.634 & 151.39 \\
SVG2~\cite{svg2} & 504.47 & 0.946 & 5.692 & 0.770 & \underline{5.374} & 0.274 & 0.148 & 0.317 & 0.416 & \textbf{0.248} & \textbf{0.227} & \textbf{0.202} & \textbf{0.600} & 181.49 \\
Radial Attention~\cite{radial} & 498.10 & 0.903 & 6.003 & 0.801 & 5.358 & 0.274 & 0.147 & 0.318 & 0.419 & 0.246 & 0.226 & 0.197 & 0.630 & \underline{141.84} \\
EasyCache~\cite{easycache} & 498.37 & 0.879 & 6.618 & \underline{0.862} & 5.105 & 0.273 & 0.138 & 0.318 & 0.384 & 0.215 & 0.197 & 0.174 & \underline{0.620} & 194.41 \\
VDN-H3~\cite{vdn_h3} & \textbf{485.91} & \underline{0.827} & \underline{5.658} & \textbf{0.871} & \textbf{5.431} & 0.274 & \textbf{0.159} & 0.319 & \underline{0.423} & 0.238 & 0.219 & 0.195 & 0.624 & 170.59 \\
\rowcolor{oursrow} \textbf{\method} & 490.60 & \textbf{0.684} & \textbf{5.636} & 0.774 & 5.363 & \textbf{0.280} & \underline{0.152} & \textbf{0.323} & \textbf{0.424} & 0.244 & 0.224 & \underline{0.201} & 0.639 & \textbf{122.57} \\
\bottomrule
\end{tabular}
\end{table*}

\begin{table*}[t]
\centering
\caption{\textbf{VBench results.} \method cuts generation time from 215.32 to 121.67 seconds ($1.770\times$ speedup), improves 12 of 16 dimensions over Dense H3, and raises the Total score from 80.74\% to 82.21\% across both semantic and quality metrics(abbreviations in Appendix~\ref{supp:vbench}).}
\label{tab:vbench}
\footnotesize
\setlength{\tabcolsep}{3.69pt}
\begin{tabular}{l*{17}{c}}
\toprule
& \multicolumn{7}{c}{Quality dimensions\upar} & \multicolumn{9}{c}{Semantic dimensions\upar} & \\
\cmidrule(lr){2-8}\cmidrule(lr){9-17}
Method & Subj. & Back. & Flick. & Smooth & Dyn. & Aest. & Imag. & Obj. & Multi. & Action & Color & Spat. & Scene & App. & Temp. & Over. & Time\downar \\
\midrule
Dense H3 & \textbf{95.42} & 95.05 & 98.86 & \textbf{99.06} & 81.94 & 62.23 & \textbf{68.54} & 47.59 & 42.49 & 94.50 & \textbf{83.44} & 67.24 & 18.97 & 20.24 & 23.51 & 25.43 & 215.32 \\
\rowcolor{oursrow} \textbf{\method} & 94.71 & \textbf{95.20} & \textbf{98.93} & 98.87 & \textbf{84.03} & \textbf{63.15} & 68.36 & \textbf{68.83} & \textbf{53.54} & \textbf{95.00} & 82.90 & \textbf{78.14} & \textbf{24.38} & \textbf{21.84} & \textbf{24.73} & \textbf{26.85} & \textbf{121.67} \\
\bottomrule
\end{tabular}
\end{table*}

\subsection{Continuous Temporal Stripes}
\label{sec:method_stripes}

As observed in Fig.~\ref{fig:stripe_probe}, a video token directs its distant attention primarily to its own spatial stripe across all frames, revealing substantial potential for attention sparsification.
Furthermore, Remark~1 has established the importance of building long-range temporal connections through video-side attention.
These observations motivate a sparse attention scheme that reduces spatial coverage while preserving temporal continuity.
We therefore retain each query's own rows in every frame to form a continuous temporal stripe. This keeps key subjects steady across the clip.

Specifically, we divide each latent frame into $S$ horizontal stripes of equal height, indexed by $s$ ($0\le s<S$).
Such horizontal-stripe arrangement has two key advantages: (i) common lateral motions like walking could be horizontally captured within a single stripe; (ii) because memory stores tokens row by row, each stripe forms a continuous block of tokens in every frame, enabling efficient memory access.

Let $\mathcal V_{f,s}$ denote the tokens of stripe $s$ in $\mathcal V_f$.
We denote the queries in horizontal stripe $s$ of frame $f$ by $Q_{f,s}$, referred to as query stripe $(f,s)$.
As Fig.~\ref{fig:method}a shows, our selected key-index set consists of two parts: (i) the set of full frames within a local temporal window around frame $f$, denoted by $\mathcal W_f$; and (ii) the set of spatially aligned stripes across all frames, corresponding to the same spatial rows as the query stripe, denoted by $\mathcal T_s$.
They are expressed as follows:
\begin{equation}
\mathcal W_f=\bigcup_{|g-f|\leq W}\mathcal V_g,\qquad
\mathcal T_s=\bigcup_{g=0}^{F-1}\mathcal V_{g,s},
\label{eq:window_stripe}
\end{equation}
where $W$ is the half-window size (resulting in a window of $2W{+}1$ frames) and $g$ iterates over all frames ($0\leq g<F$). By adding the prefix $\mathcal P$ and the dynamically chosen blocks $\mathcal G$, which will be detailed in Sec.~\ref{sec:method_routing}, the final key set for query stripe $(f,s)$ becomes:
\begin{equation}
\mathcal K_{f,s}=\mathcal P\,\cup\,\mathcal W_f\,\cup\,\mathcal T_s\,\cup\,\mathcal G.
\label{eq:key_set}
\end{equation}

Before routing, each video query attends to at most a fraction $(2W{+}1)/F+1/S$ of all video keys, with the first term covering the local window and the second covering the temporal stripe. This structured sparsity substantially reduces the attention computation.

The temporal stripe $\mathcal{T}_s$ and the local window $\mathcal{W}_f$ play complementary roles. The temporal stripe captures long-range connections across all frames, while the local window preserves continuous motion between neighboring frames. We control their costs with two parameters. A larger stripe count $S$ narrows each stripe, saving compute but reducing spatial coverage in distant frames. A larger half-window size $W$ covers more neighboring frames but increases the cost. Because their layouts are fixed, we compute their indices just once per video and share them across all layers and heads.

\subsection{Multimodal Routing for Spatial Context}
\label{sec:method_routing}

While continuous temporal stripes effectively capture long-range temporal dependencies, they restrict the spatial receptive field.
When attending to distant frames, a video query cannot see outside its own rows, potentially missing other interacting objects. The audio and text information provide natural hints for which of these missing regions matter most. 
We therefore use multimodal routing, a core mechanism that allows audio and text to guide the sparsification of video attention, as depicted in Fig.~\ref{fig:method}b.
In contrast with the methods that rely solely on video features, our proposed multimodal routing scheme exploits the joint audio-video architecture by using each layer's audio and text queries to retrieve video blocks that semantically align with the sound and text.
As continuous temporal stripes already capture temporal coherence, our proposed multimodal routing focuses on expanding the spatial context within frames.

Since our routing reuses the queries that the layer already computes, no extra forward pass is needed.
Moreover, routing runs independently on each GPU rank without cross-rank communication.
We split the video keys ordered by frame into $B$ routing blocks ($0\leq b<B$). To reduce the routing overhead, each block $b$ for attention head $h$ is represented using its mean key $\bar k_{b,h}$.
For each modality $x\in\{a,t,v\}$ (audio, text, video), the query set $\mathcal Q_{x,h}$ contains audio queries, text queries, or block-mean video queries $\bar q_{b,h}$, where $\bar q_{b,h}$ averages the video queries over exactly the tokens of block $b$ that define $\bar k_{b,h}$.
We compute scores by averaging attention across $H$ heads:
\begin{equation}
p_{x,b}=\frac{1}{H}\sum_{h=0}^{H-1}\frac{1}{|\mathcal Q_{x,h}|}\sum_{q\in\mathcal Q_{x,h}}\frac{\exp(q^{\top}\bar k_{b,h}/\sqrt d)}{\sum_{c=0}^{B-1}\exp(q^{\top}\bar k_{c,h}/\sqrt d)},
\label{eq:modality_scores}
\end{equation}
where $|\mathcal Q_{x,h}|$ is the number of queries of modality $x$ for attention head $h$. Specifically, Eq.~\eqref{eq:modality_scores} averages the attention scores within each modality rather than across all queries as a whole, preventing long text prompts from dominating the final routing score. We then use weights $\lambda_x$ with $\sum_x\lambda_x=1$ to combine the scores into the final routing score for block $b$,
\begin{equation}
r_b=\sum_{x\in\{a,t,v\}}\lambda_x\,p_{x,b}.
\label{eq:routing_scores}
\end{equation}

Text and audio queries guide the routing to retrieve video blocks matching the sound and prompt, filling details outside the stripes. A budget ratio $\rho$ limits the total number of routed blocks to $m=\lfloor\rho B\rfloor$. We select these $m$ blocks in two parts. First, to maintain a baseline coverage, we pick $|\mathcal U|=\lceil\alpha m\rceil$ anchor blocks at evenly spaced positions, where $\alpha$ is the anchor fraction. Second, we fill the remaining $m-|\mathcal U|$ spots with the blocks that have the highest routing scores $r_b$. The token indices of all $m$ selected blocks form the final set $\mathcal G$.
As shown in Eq.~\eqref{eq:key_set}, we add $\mathcal G$ to the key set of every query stripe. Each GPU rank shares this set $\mathcal G$ across all its heads.
We compute it from scratch at every layer and step.
Complete routing details are in Appendix~\ref{supp:routing}.

\subsection{System Implementation}
\label{sec:method_execution}

Each key set scatters across the sequence and varies between query stripes, but fast attention kernels require contiguous keys. Existing solutions incur high costs: gathering keys into a contiguous buffer copies data every layer (Fig.~\ref{fig:zero_copy}a), splitting keys across multiple calls requires merging partial outputs, and specialized sparse implementations~\cite{svg,svg2,radial} lose the optimizations of FlashAttention-3 (FA3)~\cite{flash3}.

As shown in Fig.~\ref{fig:zero_copy}b, all queries in a stripe share exactly the same key set, which perfectly fits one row of a page table $\Pi$~\cite{pagedattention}. By treating every single token as its own page, we can use the original key and value tensors directly without moving any data. Each row $\Pi_{f,s}$ in the page table corresponds to the indices of $\mathcal K_{f,s}$. We then batch the query stripes and compute the exact attention with just one PagedFA3 call ($\operatorname{PagedFA3}(Q_{\mathcal V},K,V,\Pi)$ in Algorithm~\ref{alg:stripeattn}):
\begin{equation}
O_{f,s}=\operatorname{Attn}(Q_{f,s},\mathcal K_{f,s})
\label{eq:selected_attention}
\end{equation}
for all query stripes, whose outputs form $O_{\mathcal V}$. Because one softmax covers the entire key set, the output exactly matches dense attention with all outside keys masked. A separate dense FA3 call computes $O_{\mathcal P}=\operatorname{Attn}(Q_{\mathcal P},\Omega)$ for the text and audio queries. 
The position part $\Pi^{\mathrm{pos}}_{f,s}$ of each row, which covers $\mathcal P\cup\mathcal W_f\cup\mathcal T_s$, is built just once per video, and each routing refresh rewrites only the routed indices.

\smallhead{Complexity analysis.} For a video of $F$ latent frames with $R$ tokens each and $S$ stripes per frame, each video query reads at most a fraction $\kappa \leq (2W{+}1)/F + 1/S + \rho$ of the $FR$ video keys, covering the local window, the temporal stripe, and multimodal routed blocks. Video-to-video attention per head therefore drops from $\mathcal{O}(F^2R^2d)$ to $\mathcal{O}(\kappa F^2R^2d)$.
Meanwhile, routing adds only $\mathcal{O}(FRd)$ operations for block means and $\mathcal{O}\big((|\mathcal{Q}_{a,h}|+|\mathcal{Q}_{t,h}|+B)Bd\big)$ for block scoring, which is negligible since $B \ll FR$.

\section{Experiments}
\label{sec:experiments}

\subsection{Experimental Setup}
\label{sec:setup}

\begin{table}[t]
\centering
\caption{\textbf{Ablation study of temporal stripes and the local window.} Continuous temporal stripes are required to preserve audio-visual synchronization, and the local window sustains motion quality.}
\label{tab:ablation_support}
\footnotesize
\setlength{\tabcolsep}{3pt}
\begin{tabularx}{\columnwidth}{Xcccc}
\toprule
Configuration & Motion\upar & TA-IB\upar & JavisScore\upar & DeSync\downar \\
\midrule
\rowcolor{oursrow} \textbf{\method} & \textbf{0.774} & \textbf{0.152} & \textbf{0.201} & \underline{0.639} \\
w/o stripe & 0.547 & 0.148 & 0.192 & 0.800 \\
w/o local window & \underline{0.724} & \underline{0.150} & \underline{0.200} & \textbf{0.608} \\
\bottomrule
\end{tabularx}
\end{table}

\begin{figure*}[t]
\centering
\includegraphics[width=\textwidth]{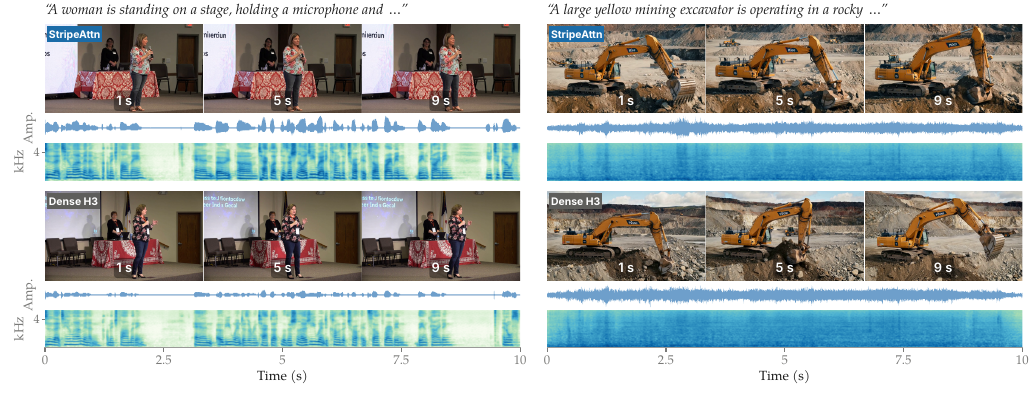}
\caption{\textbf{Qualitative comparison across scenarios.} Each case displays frames matched with audio waveforms and mel-spectrograms. StripeAttn generates a speaker with audio aligned to the microphone (left) and a digging excavator with mechanical sounds (right).}
\label{fig:visualization}
\end{figure*}

\smallhead{Implementation details.} We build \method on top of the native MiniMax-H3 model~\cite{minimaxh3} using its SGLang implementation~\cite{sglang_h3}. During inference, the sampler executes 49 denoising steps across 50 layers. Each generated sample contains 243 video frames at a resolution of $1344\times768$ and 24 frames per second (FPS), corresponding to a $10.125$-second video accompanied by 32 kHz stereo audio.

In the latent space, the video occupies $F=72$ latent frames, where each frame consists of $1{,}008$ tokens. We partition each frame into $S=8$ horizontal stripes of $126$ tokens each and set the local window half-window size to $W=1$. For multimodal routing, all video tokens are divided into $B=1{,}134$ blocks of 64 tokens. We set the budget ratio to $\rho=4\%$ and the anchor fraction to $\alpha=25\%$, selecting $m=45$ blocks per layer and step, with weights $\lambda_a=0.4$, $\lambda_t=0.3$ and $\lambda_v=0.3$. With these settings, the theoretical upper bound of Sec.~\ref{sec:method_execution} is $\kappa\leq20.7\%$, and each video query attends on average to 19.4\% of the video keys in practice (Table~\ref{supp:tab:routing}), about $5\times$ fewer than dense attention.

\smallhead{Benchmarks and metrics.} We evaluate with the same seed for each prompt on JavisBench-mini~\cite{javisdit}, which provides 1,000 prompts and computes 16 metrics at $426\times240$ and 24 FPS with 16 kHz mono audio. FVD and KVD~\cite{fvd} and FAD~\cite{fad} measure the distance of the generated video and audio to real data. TV-IB, TA-IB, and AV-IB are ImageBind similarities between text and video, text and audio, and audio and video, CLIP and CLAP score text-video and text-audio agreement, and the Audio-Visual Harmony Score (AVHScore), Contrastive Audio-Visual Pretraining (CAVP) score, and audio-visual alignment (AV-Align) score measure audio-video consistency and alignment. Additionally, VideoReward~\cite{videoreward} evaluates visual and motion quality. We evaluate temporal audio-visual misalignment using the desynchronization (DeSync) predicted by Synchformer~\cite{synchformer}, reported alongside JavisScore, which averages audio-visual embedding agreement over short windows. SyncNet confidence~\cite{syncnet} adds an independent lip-synchronization test on detected face tracks. To conduct a more fine-grained analysis of video generation quality and semantic alignment, we use VBench~\cite{vbench}, which covers 944 prompts and 16 dimensions.

\smallhead{Baselines.} We compare against efficient methods across three families. Training-free sparse attention comprises Sparse VideoGen~\cite{svg} at 25\% density, SVG2~\cite{svg2} with 400 query clusters, 1,000 key clusters, and top-$p$ of 0.9, and Radial Attention~\cite{radial} with decay 0.95.
Sparse VideoGen and SVG2 run the first five steps and the first layer densely, and Radial Attention runs the first 12 steps densely.
EasyCache~\cite{easycache} represents step caching, with a threshold of 10\% and dense computation in the first five and final steps.
VDN-H3~\cite{vdn_h3} represents training-based acceleration. Dense H3 runs dense attention with FlashAttention-3~\cite{flash3}. Appendix~\ref{supp:baselines} provides comprehensive baseline configurations.




\begin{table}[t]
\centering
\caption{\textbf{Ablation study of multimodal routing budget.} Motion quality rises with the budget ratio up to 4\% and then plateaus while latency keeps growing; 4\% gives the best TA-IB and JavisScore.}
\label{tab:ablation_routing}
\footnotesize
\setlength{\tabcolsep}{2.97pt}
\begin{tabular}{lccccc}
\toprule
Configuration & Motion\upar & TA-IB\upar & JavisScore\upar & DeSync\downar & Time\downar \\
\midrule
0\% budget & 0.715 & 0.149 & 0.199 & 0.663 & \textbf{117.23} \\
2\% budget & 0.744 & 0.150 & 0.198 & 0.635 & \underline{120.52} \\
\rowcolor{oursrow} 4\% budget \textbf{(Ours)} & \underline{0.774} & \textbf{0.152} & \textbf{0.201} & 0.639 & 122.57 \\
6\% budget & 0.771 & 0.149 & 0.199 & \textbf{0.608} & 125.23 \\
8\% budget & \textbf{0.776} & 0.149 & 0.199 & \underline{0.629} & 127.70 \\
\midrule
Uniform blocks & 0.751 & \underline{0.151} & \underline{0.200} & 0.641 & 125.29 \\
\bottomrule
\end{tabular}
\end{table}

\subsection{Main Results}
\label{sec:main_results}

\smallhead{Quantitative comparison.} 
Table~\ref{tab:main} compares all methods on JavisBench-mini.
\method generates a video in 122.57 seconds against 216.60 seconds for Dense H3, achieving a $1.767\times$ end-to-end speedup that is the highest among all the other competing baselines, including Radial Attention at 141.84 seconds, EasyCache, which skips whole steps, and VDN-H3, which requires training model weights.
Crucially, \method also preserves a high generation quality. It yields the lowest KVD at 0.684 and FAD at 5.636, while improving FVD from 496.24 to 490.60. Furthermore, unlike step-caching methods like EasyCache that sharply degrade audio quality to 5.105, our approach robustly maintains it at 5.363, proving that it accelerates generation while preserving visual or audio quality.
Table~\ref{tab:main} also demonstrates \method's improvement in prompt alignment. On JavisBench-mini, \method achieves the highest TV-IB, CLIP, and CLAP scores across competing methods. Specifically, it elevates these metrics to 0.280, 0.323, and 0.424, outperforming the Dense H3 baseline (0.273, 0.318, and 0.416, respectively). It also delivers highly competitive comprehensive performance, ranking second in TA-IB at 0.152 and the overall JavisScore at 0.201. 
We further validate \method on VBench as shown in Table~\ref{tab:vbench}, where it raises the Total score from 80.74\% to 82.21\% across both semantic and quality dimensions.

\smallhead{Qualitative results.} As shown in Fig.~\ref{fig:visualization}, \method keeps the microphone aligned with the speaker's mouth with clear speech, and matches Dense H3's excavator scene with mechanical sounds synchronized to the digging. 
These examples prove that \method generates sound that perfectly aligns with the visuals. Appendix~\ref{supp:qualitative} provides more examples on JavisBench-mini and VBench.

\begin{table}[t]
\centering
\caption{\textbf{Ablation study of routing refresh frequency.} Sparser refresh saves at most 2.1 seconds but lowers visual and motion quality, raises FAD, and can worsen DeSync.}
\label{tab:ablation_refresh}
\footnotesize
\setlength{\tabcolsep}{2.97pt}
\begin{tabular}{lccccc}
\toprule
Refresh schedule & Motion\upar & Visual\upar & FAD\downar & DeSync\downar & Time\downar \\
\midrule
\rowcolor{oursrow} \textbf{\method} & \textbf{0.774} & \textbf{2.232} & \textbf{5.636} & \textbf{0.639} & 122.57 \\
Every 2 steps & 0.754 & 2.217 & 5.709 & \underline{0.642} & \underline{120.78} \\
Every 5 steps & \underline{0.764} & \underline{2.224} & \underline{5.674} & 0.666 & \textbf{120.49} \\
Shared by 2 layers & 0.763 & 2.222 & 5.885 & 0.674 & 121.55 \\
\bottomrule
\end{tabular}
\end{table}

\begin{table}[t]
\centering
\caption{\textbf{Ablation of cross-modal attention.} Cutting either direction of direct audio-video attention lowers TA-IB and JavisScore and sharply worsens DeSync.}
\label{tab:ablation_crossmodal}
\footnotesize
\setlength{\tabcolsep}{2.12pt}
\begin{tabular}{lcccc}
\toprule
Configuration & Motion\upar & TA-IB\upar & JavisScore\upar & DeSync\downar \\
\midrule
\rowcolor{oursrow} \textbf{\method} & 0.774 & \textbf{0.152} & \textbf{0.201} & \textbf{0.639} \\
Audio queries w/o video keys & \textbf{0.787} & 0.144 & 0.180 & 0.827 \\
Video queries w/o audio keys & \underline{0.784} & \underline{0.148} & \underline{0.196} & \underline{0.819} \\
\bottomrule
\end{tabular}
\end{table}

\subsection{Ablation Study}
\label{sec:ablations}

\smallhead{Ablation of temporal stripes and the local window.}
As shown in Table~\ref{tab:ablation_support}, removing temporal stripes reduces inference time, but severely hurts motion quality from 0.774 to 0.547 and increases DeSync from 0.639 to 0.800. Adding continuous temporal stripes recovers most of both gaps, lifting JavisScore from 0.192 to 0.201.
Conversely, removing the local window primarily reduces motion quality to 0.724 while keeping DeSync close to Dense H3 at 0.608. 
These results confirm that continuous temporal stripes anchor long-range temporal dependencies, while the local window preserves short-range motion consistency.

\smallhead{Ablation of multimodal routing budget.}
As shown in Table~\ref{tab:ablation_routing}, disabling routing (0\% budget) lowers motion quality to 0.715, whereas 2\% and 4\% budgets raise it to 0.744 and 0.774. Increasing the budget to 6\% and 8\% adds 2.7 and 5.1 seconds of runtime without further quality gains, and extra distant keys even introduce noise that slightly degrades audio-visual synchronization. Since a 4\% budget also yields the best TA-IB and JavisScore, we adopt 4\% as default. 
Finally, replacing multimodal routing with uniform selection drops motion quality and degrades TA-IB, JavisScore, and DeSync, proving spatial context comes from content-aware routing rather than simply adding keys.

\smallhead{Ablation of routing refresh frequency.}
As shown in Table~\ref{tab:ablation_refresh}, refreshing routed blocks every two or five steps, or sharing them across adjacent layers, saves only 1-2 seconds while degrading generation quality.
Motion quality drops from 0.774 to between 0.754 and 0.764, visual quality falls from 2.232 to between 2.217 and 2.224, and FAD rises from 5.636 to between 5.674 and 5.885.
Refreshing every five steps or sharing routes across adjacent layers also degrades audio-visual synchrony, raising DeSync from 0.639 to 0.666 and 0.674, respectively.
Since attention patterns change across layers and denoising steps, we refresh the routed blocks in every layer and step.

\smallhead{Ablation of cross-modal attention.} Table~\ref{tab:ablation_crossmodal} evaluates audio-video alignment by disabling cross-modal attention in each direction. 
With audio queries w/o video keys, DeSync worsens from 0.639 to 0.827 and SyncNet confidence drops by 0.357, while with video queries w/o audio keys, DeSync worsens to 0.819 and SyncNet confidence drops by 1.023.
Synchrony thus requires both directions, motivating \method to keep cross-modal attention exact, where SyncNet confidence reaches 1.506 (vs.\ 1.602 of Dense H3) and the in-sync track share matches Dense H3 with McNemar $p$ of 0.87.
Comparison with the local-window ablation highlights that continuous temporal stripes and cross-modal attention anchor synchrony, while the local window captures fine-grained local motion.
\section{Conclusion}
\label{sec:conclusion}

In this paper, we propose \method, a training-free sparse attention mechanism for efficient joint audio-video generation.
Since video tokens dominate attention computation, \method keeps cross-modal connections exact and sparsifies only redundant video-to-video attention.
Building on the finding that distant attention concentrates on a token's own spatial stripe, continuous temporal stripes and a local window anchor motion consistency and audio-visual synchrony, while multimodal routing lets audio and text retrieve semantically aligned video blocks for spatial context.
Furthermore, zero-copy Paged FlashAttention-3 execution directly accesses scattered keys.
On MiniMax-H3, \method achieves leading end-to-end and attention speedups of about $1.8\times$ and $3\times$, while yielding the lowest KVD and FAD and raising the VBench Total score to 82.21\%.
Future work can combine attention sparsification with feed-forward network (FFN) optimizations, such as quantization and caching, and explore adaptive sparsity. 

\label{main:content_end}
\section*{LLM Usage Statement}

We used ChatGPT and Claude for language editing. ChatGPT was used to check grammar and refine wording. Claude was used to proofread the manuscript. Besides, it fixed typos, and grammar, checked numbers and cross-references. The authors are fully responsible for all content, regardless of AI use.
{
\small
\bibliographystyle{ieeenat_fullname}
\bibliography{main}
}
\clearpage
\appendix
\renewcommand{\theHtable}{appendix.\arabic{table}}
\renewcommand{\theHfigure}{appendix.\arabic{figure}}
\renewcommand{\theHequation}{appendix.\arabic{equation}}
\setcounter{table}{0}
\renewcommand{\thetable}{A\arabic{table}}
\setcounter{figure}{0}
\renewcommand{\thefigure}{A\arabic{figure}}
\setcounter{equation}{0}
\renewcommand{\theequation}{A\arabic{equation}}
\maketitlesupplementary
\setcounter{topnumber}{2}
\renewcommand{\dbltopfraction}{0.95}
\setcounter{dbltopnumber}{3}
\renewcommand{\dblfloatpagefraction}{0.85}
\renewcommand{\topfraction}{0.95}
\renewcommand{\textfraction}{0.05}
\renewcommand{\floatpagefraction}{0.85}
\makeatletter
\setlength{\@fptop}{0pt}
\makeatother
This appendix gives the complete evidence behind the main paper. Sec.~\ref{supp:inference} formalizes the key sets, routing, and paged execution and breaks down the runtime, including a kernel-level zero-copy benchmark, and Sec.~\ref{supp:setup} gives the model, sampling, hardware, and baseline settings. 
Sec.~\ref{supp:quality} reports every benchmark metric and the SyncNet check and evaluates early-vs.-late full-clip consistency, Sec.~\ref{supp:ablations} reports all metrics for the ablations under the configuration names of Tables~\ref{tab:ablation_support}, \ref{tab:ablation_routing}, \ref{tab:ablation_refresh}, and~\ref{tab:ablation_crossmodal}, Sec.~\ref{supp:mechanism} details the attention probes of Dense H3, and Sec.~\ref{supp:qualitative} presents further qualitative comparisons with Dense H3 on JavisBench-mini and VBench.

\section{Algorithmic and System Design Details}
\label{supp:inference}

\subsection{Formal Definition of Key Sets}
\label{supp:notation}

We separate full-sequence indices, within-frame positions, query stripes, and routing blocks. The video occupies $F$ latent frames of $R$ tokens each. Let $\mathcal P$ be the set of text and audio prefix indices and let $n_{\mathcal P}=|\mathcal P|$. A video token at latent frame $f$ and flattened within-frame position $u$ has full-sequence index
\begin{equation}
\operatorname{idx}(f,u)=n_{\mathcal P}+fR+u,
\label{supp:eq:index}
\end{equation}
where $0\leq f<F$ and $0\leq u<R$. The offset $n_{\mathcal P}$ keeps prefix and video indices disjoint. The full index set is $\Omega=\mathcal P\cup\{\operatorname{idx}(f,u)\}$ over these ranges.

Each frame is divided into $S=8$ equal stripes. Stripe $s$ corresponds to the flattened interval
\begin{equation}
J_s=\{u\in\mathbb Z\mid sR/S\leq u<(s+1)R/S\}.
\label{supp:eq:stripe}
\end{equation}
Query stripe $(f,s)$ contains the 126 tokens in stripe $s$ of frame $f$, spanning three latent rows and the full width of 42 columns. Each query stripe lies within one frame, giving 576 query stripes. Routing operates on separate 64-token blocks, defined in Sec.~\ref{supp:routing}.

In these indices, the stripe indices of Eq.~\eqref{eq:window_stripe} are $\mathcal V_{g,s}=\{\operatorname{idx}(g,u)\mid u\in J_s\}$, so the local window and the temporal stripe of query stripe $(f,s)$ are
\begin{equation}
\begin{aligned}
\mathcal W_f&=\{\operatorname{idx}(g,u)\mid |g-f|\leq W,\ 0\leq u<R\},\\
\mathcal T_s&=\{\operatorname{idx}(g,u)\mid 0\leq g<F,\ u\in J_s\},
\end{aligned}
\label{supp:eq:static}
\end{equation}
where $g$ ranges over valid latent frames, and the union in Eq.~\eqref{eq:key_set} counts the stripe indices inside the window once. The default half-window size is $W=1$. An interior query stripe reads three complete frames and the matching stripe in each of the other 69 frames. A boundary query stripe reads two complete frames and the matching stripe in each of the other 70 frames. The full key set is
\begin{equation}
\mathcal K_{f,s}=\mathcal P\cup\mathcal W_f\cup\mathcal T_s\cup\mathcal G,
\label{supp:eq:support}
\end{equation}
where $\mathcal G$ holds the token indices of the routed blocks and the union removes overlaps. Text and audio queries attend to all keys in $\Omega$.

\subsection{Detailed Multimodal Routing}
\label{supp:routing}

Routing adds content-selected regions to the prefix, window, and stripe keys, which already fix temporal coverage. We divide the frame-major video-key sequence into $B=1{,}134$ contiguous blocks of 64 tokens and compute their mean keys $\bar k_{b,h}$. Let $\mathcal Q_{a,h}$ and $\mathcal Q_{t,h}$ contain the current audio and text queries for head $h$.
Let $\mathcal Q_{v,h}$ contain the $B=1{,}134$ block-mean video queries $\bar q_{b,h}$, each averaged over the same 64 tokens as $\bar k_{b,h}$, so the video score is computed from these 1,134 queries.
All of these queries are already available from the current layer.

For modality $x\in\{a,t,v\}$, each query produces a distribution over all video-key blocks, and Eq.~\eqref{eq:modality_scores} averages these distributions over the modality's queries and the $H$ heads of the rank. Here $|\mathcal Q_{x,h}|$ is the number of queries for that modality in head $h$, and an empty modality contributes the uniform distribution over blocks. The routing score $r_b$ of Eq.~\eqref{eq:routing_scores} uses the weights $\lambda_a=0.4$ and $\lambda_t=\lambda_v=0.3$.

With budget ratio $\rho$ and anchor fraction $\alpha$, routing keeps $m=\lfloor\rho B\rfloor$ blocks, of which $|\mathcal U|=\lceil\alpha m\rceil$ are anchor blocks at fixed, evenly spaced positions, and the remaining $m-|\mathcal U|$ are the top-ranked non-anchor blocks. With $\rho=4\%$ and $\alpha=25\%$, this gives $m=45$, 12 anchor blocks, and 33 top-ranked blocks. Expanding these blocks into full-sequence video indices gives $\mathcal G$.
Each GPU rank routes independently with its own 14 heads, using current-layer queries and keys at every step.
Audio, text, and video scores choose spatial regions, and position alone defines the stripes.

\subsection{System Implementation Details}
\label{supp:execution}

\begin{table}[t]
\centering
\caption{\textbf{End-to-end runtime breakdown on JavisBench-mini.} We detail the time cost of each model component in seconds. The paged FlashAttention-3 implementation reduces the attention stack overhead by $3.07\times$ (from 141.50 to 46.04 seconds) while maintaining the original execution cost of other Dense H3 stages. End-to-end times match Table~\ref{tab:main}, and component times are measured separately.}
\label{supp:tab:runtime}
\small
\setlength{\tabcolsep}{3pt}
\begin{tabular*}{\columnwidth}{@{\extracolsep{\fill}}lrr@{}}
\toprule
Component & Dense H3 & \textbf{\method} \\
\midrule
Attention stack & 141.50 & \textbf{46.04} \\
\quad Video-query paged FA3 & --- & 39.40 \\
\quad Text, audio, and padding FA3 & --- & 2.63 \\
\quad Routing and page tables & --- & 4.01 \\
FFN & 33.00 & 33.57 \\
QKV, QK norm., RoPE, output & 24.29 & 25.45 \\
Ulysses communication & 8.29 & 8.17 \\
Block norms, gates, and other work & 5.91 & 5.94 \\
\midrule
DiT total & 212.99 & \textbf{119.17} \\
Outside the DiT & 3.61 & 3.40 \\
\midrule
End-to-end & 216.60 & \textbf{122.57} \\
\bottomrule
\end{tabular*}
\end{table}

The key sets are scattered over the sequence and differ across query stripes, so \method reads them through the paged interface of FA3 instead of copying them. Each layer holds its keys and values as tensors with one row per token. Inserting a unit page axis views them as a paged cache whose pages hold exactly one token, so page $i$ is token $i$ and no data moves. The single-token page table $\Pi$ has one row per video query stripe, and row $\Pi_{f,s}$ lists the token indices of $\mathcal K_{f,s}$. Rows differ in length, so a per-row key count tells the kernel how many entries of each row to read. The part of each row that covers $\mathcal P\cup\mathcal W_f\cup\mathcal T_s$ depends only on position and is built once per video. At each routing refresh, GPU-side indexing writes the routed indices that a row does not already contain after this part and updates its key count.

Algorithm~\ref{alg:stripeattn} specifies one rank's attention call. The video queries stay in their original order, and cumulative query offsets mark each query stripe as one batch element, so a single paged call to \texttt{flash\_attn\_with\_kvcache}~\cite{flash3} evaluates all of them with one softmax over each complete key set. A dense FA3 call through the variable-length interface evaluates the text and audio queries against all keys in $\Omega$. The padding tokens that the official pipeline appends form a separate attention document and keep their original attention call, so they never mix with text, audio, or video tokens. The official FA3 kernels perform all attention computation, and routing and page-table construction only supply indices.

Table~\ref{supp:tab:runtime} breaks down the runtime on JavisBench-mini. The attention stack shrinks from 141.50 to 46.04 seconds, a $3.07\times$ reduction, and its share of DiT time falls from 66\% to 39\%. FFN, projections, communication, and normalization keep their Dense H3 cost and now bound the end-to-end gain. Routing and page-table upkeep take 4.01 seconds, 3.4\% of DiT time. Most of the attention time goes to the paged FA3 call that reads the selected keys, at 39.40 seconds, and the dense call for text, audio, and padding queries takes 2.63 seconds.

\paragraph{Zero-copy execution vs.\ gather-then-attend.}
We evaluate the effect of zero-copy execution on a single H100 using the same $Q$, $K$, and $V$ tensors as the main method, with 14 heads, $d=128$, and 73,463 tokens. All sparse variants use the same mask with 19.44\% video-key coverage, and timings include index or page-table construction from the routing output. The shared routing-score computation takes an additional 1.48 ms.
Table~\ref{supp:tab:zero-copy} compares PagedFA3 with gathering the selected keys and values into contiguous buffers before variable-length FA3, alongside Dense FA3 as a reference.

\begin{table}[t]
\centering
\small
\setlength{\tabcolsep}{3pt}
\renewcommand{\thetable}{A1b}
\renewcommand{\theHtable}{appendix.1b}
\caption{Comparison of zero-copy PagedFA3 and gather-then-attend under the same sparse mask. Bold and underline mark the best and second-best sparse methods, excluding the dense reference. Ties use matching unrounded scores where available; otherwise, tied values share a rank.}
\label{supp:tab:zero-copy}
\addtocounter{table}{-1}
\begin{tabularx}{\columnwidth}{@{}Xrr@{}}
\toprule
Method & Time (ms) & \twohead{Extra peak}{memory (GiB)} \\
\midrule
Dense FA3 & 53.96 & --- \\
Gather (full) & \underline{62.89} & 58.3 \\
Gather (stripes) & 63.99 & \underline{13.2} \\
\rowcolor{oursrow} \textbf{PagedFA3 (ours, zero-copy)} & \textbf{16.42} & \textbf{0.28} \\
\bottomrule
\end{tabularx}
\end{table}

Both Gather variants use variable-length FA3 after copying the selected keys and values. Gather (full) copies approximately 57.7 GiB of K/V data, requires 58.3 GiB of additional peak memory, and takes 62.89 ms, exceeding the 53.96 ms of Dense FA3 despite sparse attention. Gather (stripes) processes 64 stripes per chunk, reducing the additional peak memory to 13.2 GiB but still taking 63.99 ms. PagedFA3 takes only 16.42 ms with 0.28 GiB of additional peak memory, giving a $3.8\times$ speedup over full-copy gathering under the same sparse mask. Its maximum numerical error against an FP32 reference is on the BF16 scale, $3\text{--}5\times10^{-4}$, while text and audio outputs are bitwise identical to Dense FA3. This comparison verifies the system benefit of zero-copy execution from the reduction in attention computation due to sparsity.

\section{Experimental Setup and Reproducibility}
\label{supp:setup}

\subsection{Model Architecture and Sequence Formulation}
\label{supp:arch}

\method runs inside MiniMax-H3 Base FL2VA~\cite{minimaxh3}, a 33B single-stream diffusion transformer that processes text, audio, and video tokens together. The model has 50 layers, and each GPU rank has $H=14$ attention heads with dimension $d=128$. The video sequence has $F=72$ latent frames and $R=1008$ tokens per frame, arranged as 24 rows by 42 columns, and each latent frame corresponds to about 3.4 output video frames. The sequence contains 72,576 video tokens, 810 audio tokens, and a prompt-dependent number of text tokens, so video accounts for more than 98\% of the tokens. Only the attention operator changes, and text encoding, the scheduler, VAE decoding, and MP4 assembly follow the official pipeline.

\subsection{Sampling and Hardware Configuration}
\label{supp:timing-protocol}

We use the official 768p reproducibility request and SGLang implementation~\cite{sglang_h3}, with \texttt{torch.compile} disabled. Each request generates a $1344\times768$ video with 243 frames at 24 FPS, lasting 10.125 seconds, together with 32 kHz stereo audio.
Sampling uses 50 sigma points and 49 steps, video and audio flow shifts of 12 and 3, respectively, and one DiT forward pass per step.
\method applies sparse video attention and refreshes routing in every layer of all 49 steps.
Each request runs in bfloat16 (BF16) precision on four H100 GPUs with two-way tensor parallelism and two-way Ulysses sequence parallelism (TP2/Ulysses2).

End-to-end timing begins with a warm request and ends when the complete audio-visual MP4 is written. Each model launch receives one warmup request. Each evaluated video is timed once, and loading and warmup are excluded from the means. DiT time sums CUDA Event durations over the 49 forward passes, averaged over the four ranks. Methods use the same prompts, seeds, and evaluation pipeline. Speedup is the ratio of the Dense H3 mean runtime to the method mean runtime.

\subsection{Baseline Configurations}
\label{supp:baselines}

Dense H3 runs the original model with dense FlashAttention-3 attention. All methods except VDN-H3 run in BF16 with TP2/Ulysses2 parallelism.
Sparse VideoGen~\cite{svg} uses 25\% density, dense attention in the first five steps, and a dense first layer.
SVG2~\cite{svg2} uses 400 query clusters, 1,000 key clusters, top-$p$ 0.9, dense attention in the first five steps, and a dense first layer.
Radial Attention~\cite{radial} uses a decay coefficient of 0.95 and 12 dense initial steps.
When adapted to MiniMax-H3, all three video sparse-attention baselines like Sparse VideoGen, SVG2, and Radial Attention preserve exact dense bidirectional cross-modal attention involving text and audio, as does \method.
Sparsification is applied only to video-to-video attention.
EasyCache~\cite{easycache} uses a threshold of 10\% and performs complete computation in the first five steps and the final step.
VDN-H3~\cite{vdn_h3} uses its officially released trained weights and official optimal inference stack.
For timing, VDN-H3 runs in FP8 with four-GPU Ulysses sequence parallelism to respect its officially optimized deployment configuration.

\begin{table*}[t]
\centering
\footnotesize
\setlength{\tabcolsep}{3.09pt}
\caption{\textbf{Comprehensive evaluation on JavisBench-mini.} We compare StripeAttn with competing methods across all official metrics. StripeAttn sets a new state of the art in end-to-end speed while maintaining the best distribution quality in KVD and FAD and textual alignment in TV-IB, CLIP, and CLAP. Time is the mean end-to-end time in seconds. $\uparrow$ means higher is better, and $\downarrow$ means lower is better. Bold and underline mark the best and second-best accelerated methods, excluding Dense H3, as in Table~\ref{tab:main}.}
\label{supp:tab:javis}
\begin{tabular}{l*{17}{c}}
\toprule
& & \multicolumn{6}{c}{AV quality} & \multicolumn{4}{c}{Text consistency} & \multicolumn{3}{c}{AV consistency} & \multicolumn{3}{c}{AV synchrony} \\
\cmidrule(lr){3-8}\cmidrule(lr){9-12}\cmidrule(lr){13-15}\cmidrule(lr){16-18}
Method & \rothead{Time\downar} & \rothead{FVD\downar} & \rothead{KVD\downar} & \rothead{FAD\downar} & \rothead{Visual\upar} & \rothead{Motion\upar} & \rothead{Audio\upar} & \rothead{TV-IB\upar} & \rothead{TA-IB\upar} & \rothead{CLIP\upar} & \rothead{CLAP\upar} & \rothead{AV-IB\upar} & \rothead{CAVP\upar} & \rothead{AVHScore\upar} & \rothead{JavisScore\upar} & \rothead{AV-Align\upar} & \rothead{DeSync\downar} \\
\midrule
Dense H3 & 216.60 & 496.24 & 0.811 & 5.766 & 2.287 & 0.804 & 5.393 & 0.273 & 0.147 & 0.318 & 0.416 & 0.245 & 0.796 & 0.225 & 0.200 & 0.316 & 0.595 \\
Sparse VideoGen~\cite{svg} & 151.39 & \underline{489.90} & 0.855 & 5.717 & 2.281 & 0.782 & 5.364 & \underline{0.276} & 0.150 & \underline{0.319} & 0.420 & \underline{0.246} & \underline{0.797} & \underline{0.226} & 0.199 & \textbf{0.316} & 0.634 \\
SVG2~\cite{svg2} & 181.49 & 504.47 & 0.946 & 5.692 & 2.100 & 0.770 & \underline{5.374} & 0.274 & 0.148 & 0.317 & 0.416 & \textbf{0.248} & 0.796 & \textbf{0.227} & \textbf{0.202} & \textbf{0.316} & \textbf{0.600} \\
Radial Attention~\cite{radial} & \underline{141.84} & 498.10 & 0.903 & 6.003 & \underline{2.320} & 0.801 & 5.358 & 0.274 & 0.147 & 0.318 & 0.419 & 0.246 & \underline{0.797} & 0.226 & 0.197 & \textbf{0.316} & 0.630 \\
EasyCache~\cite{easycache} & 194.41 & 498.37 & 0.879 & 6.618 & 2.268 & \underline{0.862} & 5.105 & 0.273 & 0.138 & 0.318 & 0.384 & 0.215 & \textbf{0.798} & 0.197 & 0.174 & 0.292 & \underline{0.620} \\
VDN-H3~\cite{vdn_h3} & 170.59 & \textbf{485.91} & \underline{0.827} & \underline{5.658} & \textbf{2.327} & \textbf{0.871} & \textbf{5.431} & 0.274 & \textbf{0.159} & 0.319 & \underline{0.423} & 0.238 & \underline{0.797} & 0.219 & 0.195 & \underline{0.314} & 0.624 \\
\rowcolor{oursrow} \textbf{\method} & \textbf{122.57} & 490.60 & \textbf{0.684} & \textbf{5.636} & 2.232 & 0.774 & 5.363 & \textbf{0.280} & \underline{0.152} & \textbf{0.323} & \textbf{0.424} & 0.244 & 0.796 & 0.224 & \underline{0.201} & 0.312 & 0.639 \\
\bottomrule
\end{tabular}
\end{table*}

\begin{table*}[t]
\centering
\footnotesize
\setlength{\tabcolsep}{2.53pt}
\caption{\textbf{Comprehensive evaluation on VBench.} We report all 16 VBench dimension scores alongside semantic and quality aggregates. Evaluating across two seed groups reveals that StripeAttn consistently outperforms Dense H3 in the overall Total score, driven by significant gains in object and scene-level semantic dimensions. $\uparrow$ means higher is better. Bold marks the better aggregate result between Dense H3 and \method; seed-group rows are not ranked.}
\label{supp:tab:vbench-groups}
\begin{tabular}{l*{19}{c}}
\toprule
& \multicolumn{7}{c}{Quality dimensions\upar} & \multicolumn{9}{c}{Semantic dimensions\upar} & \multicolumn{3}{c}{Aggregate\upar} \\
\cmidrule(lr){2-8}\cmidrule(lr){9-17}\cmidrule(lr){18-20}
Method & Subj. & Back. & Flick. & Smooth & Dyn. & Aest. & Imag. & Obj. & Multi. & Action & Color & Spat. & Scene & App. & Temp. & Over. & Qual. & Sem. & Total \\
\midrule
Dense H3 & \textbf{95.42} & 95.05 & 98.86 & \textbf{99.06} & 81.94 & 62.23 & \textbf{68.54} & 47.59 & 42.49 & 94.50 & \textbf{83.44} & 67.24 & 18.97 & 20.24 & 23.51 & 25.43 & 85.27 & 62.62 & 80.74 \\
\quad Group 1 & 95.52 & 95.22 & 98.75 & 99.08 & 84.72 & 61.90 & 68.98 & 43.83 & 44.59 & 94.00 & 85.75 & 63.31 & 17.08 & 20.21 & 23.32 & 25.01 & 85.51 & 61.75 & 80.76 \\
\quad Group 2 & 95.32 & 94.89 & 98.97 & 99.05 & 79.17 & 62.55 & 68.10 & 51.34 & 40.40 & 95.00 & 81.13 & 71.16 & 20.86 & 20.27 & 23.71 & 25.85 & 85.02 & 63.50 & 80.72 \\
\midrule
\rowcolor{oursrow} \textbf{\method} & 94.71 & \textbf{95.20} & \textbf{98.93} & 98.87 & \textbf{84.03} & \textbf{63.15} & 68.36 & \textbf{68.83} & \textbf{53.54} & \textbf{95.00} & 82.90 & \textbf{78.14} & \textbf{24.38} & \textbf{21.84} & \textbf{24.73} & \textbf{26.85} & \textbf{85.37} & \textbf{69.58} & \textbf{82.21} \\
\quad Group 1 & 94.90 & 95.36 & 98.91 & 98.88 & 83.33 & 63.43 & 68.50 & 69.30 & 50.38 & 94.00 & 81.15 & 76.22 & 22.53 & 21.67 & 24.57 & 26.67 & 85.45 & 68.34 & 82.03 \\
\quad Group 2 & 94.53 & 95.04 & 98.95 & 98.86 & 84.72 & 62.86 & 68.22 & 68.35 & 56.71 & 96.00 & 84.64 & 80.05 & 26.24 & 22.01 & 24.89 & 27.03 & 85.30 & 70.81 & 82.40 \\
\bottomrule
\end{tabular}
\end{table*}

\begin{table}[t]
\centering
\small
\setlength{\tabcolsep}{4pt}
\caption{\textbf{Lip-synchronization evaluation via SyncNet confidence on JavisBench-mini.} We benchmark exact audio-visual alignment on valid face tracks extracted from the generated videos. Differences are paired over the face tracks detected in both videos of each comparison. StripeAttn preserves the dense cross-modal temporal structure, achieving a confidence score closely matching the Dense H3.}
\label{supp:tab:syncnet}
\begin{tabularx}{\columnwidth}{@{}Xrrr@{}}
\toprule
Comparison & First & Second & Difference \\
\midrule
Dense H3 to next-video audio & 1.414 & 0.283 & $-$1.131 \\
Dense H3 to \method & 1.602 & 1.506 & $-$0.095 \\
\method to audio queries w/o video keys & 1.433 & 1.076 & $-$0.357 \\
No audio score to video queries w/o audio keys & 1.424 & 0.400 & $-$1.023 \\
\bottomrule
\end{tabularx}
\end{table}

\begin{table*}[t]
\centering
\footnotesize
\setlength{\tabcolsep}{2.83pt}
\caption{\textbf{Comprehensive metrics for the ablation study of temporal stripes and the local window on JavisBench-mini.} The \method, w/o stripe, and w/o local window rows follow Table~\ref{tab:ablation_support}, w/ temporal subsampling is the variant of Fig.~\ref{supp:fig:subsampling}, w/ random remote blocks replaces stripes at a closely matched video-key budget, and the last two add dense warmup to \method. Time is the mean end-to-end time in seconds on JavisBench-mini. Removing temporal stripes yields the highest DeSync, at 0.800. $\uparrow$ means higher is better, and $\downarrow$ means lower is better.}
\label{supp:tab:support}
\begin{tabular}{l*{17}{c}}
\toprule
& & \multicolumn{6}{c}{AV quality} & \multicolumn{4}{c}{Text consistency} & \multicolumn{3}{c}{AV consistency} & \multicolumn{3}{c}{AV synchrony} \\
\cmidrule(lr){3-8}\cmidrule(lr){9-12}\cmidrule(lr){13-15}\cmidrule(lr){16-18}
Configuration & \rothead{Time\downar} & \rothead{FVD\downar} & \rothead{KVD\downar} & \rothead{FAD\downar} & \rothead{Visual\upar} & \rothead{Motion\upar} & \rothead{Audio\upar} & \rothead{TV-IB\upar} & \rothead{TA-IB\upar} & \rothead{CLIP\upar} & \rothead{CLAP\upar} & \rothead{AV-IB\upar} & \rothead{CAVP\upar} & \rothead{AVHScore\upar} & \rothead{JavisScore\upar} & \rothead{AV-Align\upar} & \rothead{DeSync\downar} \\
\midrule
Dense H3 & 216.60 & 496.24 & 0.811 & 5.766 & 2.287 & 0.804 & 5.393 & 0.273 & 0.147 & 0.318 & 0.416 & 0.245 & 0.796 & 0.225 & 0.200 & 0.316 & 0.595 \\
\rowcolor{oursrow} \method & 122.57 & 490.60 & 0.684 & 5.636 & 2.232 & 0.774 & 5.363 & 0.280 & 0.152 & 0.323 & 0.424 & 0.244 & 0.796 & 0.224 & 0.201 & 0.312 & 0.639 \\
w/o stripe & 96.95 & 522.01 & 0.584 & 5.466 & 2.066 & 0.547 & 5.357 & 0.281 & 0.148 & 0.318 & 0.413 & 0.249 & 0.794 & 0.221 & 0.192 & 0.332 & 0.800 \\
w/o local window & 117.39 & 483.64 & 0.568 & 5.825 & 2.173 & 0.724 & 5.333 & 0.281 & 0.150 & 0.324 & 0.423 & 0.244 & 0.797 & 0.224 & 0.200 & 0.312 & 0.608 \\
w/ temporal subsampling & 107.32 & 484.70 & 0.650 & 5.657 & 2.212 & 0.779 & 5.367 & 0.281 & 0.148 & 0.322 & 0.422 & 0.247 & 0.795 & 0.224 & 0.199 & 0.314 & 0.698 \\
w/ random remote blocks & 117.92 & 512.87 & 0.589 & 5.675 & 2.124 & 0.752 & 5.386 & 0.280 & 0.147 & 0.318 & 0.421 & 0.246 & 0.793 & 0.221 & 0.195 & 0.326 & 0.708 \\
\midrule
\multicolumn{18}{l}{\textit{Dense warmup}} \\
\quad 2 dense initial steps & 126.14 & 487.37 & 0.733 & 5.635 & 2.244 & 0.784 & 5.369 & 0.279 & 0.148 & 0.321 & 0.423 & 0.241 & 0.796 & 0.221 & 0.196 & 0.316 & 0.663 \\
\quad 5 dense initial steps & 132.30 & 489.81 & 0.879 & 5.995 & 2.261 & 0.781 & 5.356 & 0.276 & 0.148 & 0.319 & 0.418 & 0.241 & 0.797 & 0.221 & 0.197 & 0.314 & 0.647 \\
\bottomrule
\end{tabular}
\end{table*}

\begin{table*}[t]
\centering
\footnotesize
\setlength{\tabcolsep}{2.39pt}
\caption{\textbf{Comprehensive metrics for the ablation study of multimodal routing on JavisBench-mini.} The first five rows follow Table~\ref{tab:ablation_routing}, the next three change the selection rule, and Row-wise queries averages video queries within each spatial row. Keys is the mean fraction of video keys read per video query, and Time is the mean end-to-end time in seconds on JavisBench-mini. The default rule gives the highest motion quality among the selection rules, and budgets above 4\% raise runtime without a consistent quality gain. $\uparrow$ means higher is better, and $\downarrow$ means lower is better.}
\label{supp:tab:routing}
\begin{tabular}{l*{18}{c}}
\toprule
& & & \multicolumn{6}{c}{AV quality} & \multicolumn{4}{c}{Text consistency} & \multicolumn{3}{c}{AV consistency} & \multicolumn{3}{c}{AV synchrony} \\
\cmidrule(lr){4-9}\cmidrule(lr){10-13}\cmidrule(lr){14-16}\cmidrule(lr){17-19}
Configuration & \rothead{Keys} & \rothead{Time\downar} & \rothead{FVD\downar} & \rothead{KVD\downar} & \rothead{FAD\downar} & \rothead{Visual\upar} & \rothead{Motion\upar} & \rothead{Audio\upar} & \rothead{TV-IB\upar} & \rothead{TA-IB\upar} & \rothead{CLIP\upar} & \rothead{CLAP\upar} & \rothead{AV-IB\upar} & \rothead{CAVP\upar} & \rothead{AVHScore\upar} & \rothead{JavisScore\upar} & \rothead{AV-Align\upar} & \rothead{DeSync\downar} \\
\midrule
0\% budget & 16.1\% & 117.23 & 477.24 & 0.588 & 5.764 & 2.160 & 0.715 & 5.313 & 0.282 & 0.149 & 0.324 & 0.425 & 0.242 & 0.796 & 0.222 & 0.199 & 0.314 & 0.663 \\
2\% budget & 17.7\% & 120.52 & 485.85 & 0.627 & 5.849 & 2.201 & 0.744 & 5.346 & 0.281 & 0.150 & 0.323 & 0.423 & 0.242 & 0.796 & 0.223 & 0.198 & 0.313 & 0.635 \\
\rowcolor{oursrow} 4\% budget (Ours) & 19.4\% & 122.57 & 490.60 & 0.684 & 5.636 & 2.232 & 0.774 & 5.363 & 0.280 & 0.152 & 0.323 & 0.424 & 0.244 & 0.796 & 0.224 & 0.201 & 0.312 & 0.639 \\
6\% budget & 21.1\% & 125.23 & 492.68 & 0.735 & 5.821 & 2.253 & 0.771 & 5.366 & 0.280 & 0.149 & 0.323 & 0.421 & 0.243 & 0.796 & 0.223 & 0.199 & 0.314 & 0.608 \\
8\% budget & 22.8\% & 127.70 & 488.86 & 0.690 & 5.701 & 2.250 & 0.776 & 5.362 & 0.279 & 0.149 & 0.323 & 0.421 & 0.243 & 0.797 & 0.223 & 0.199 & 0.314 & 0.629 \\
\midrule
\multicolumn{19}{l}{\textit{Selection rule}} \\
\quad Uniform blocks & 19.4\% & 125.29 & 490.98 & 0.708 & 5.667 & 2.209 & 0.751 & 5.348 & 0.281 & 0.151 & 0.324 & 0.424 & 0.245 & 0.796 & 0.224 & 0.200 & 0.318 & 0.641 \\
\quad No audio score & 19.4\% & 122.65 & 500.35 & 0.773 & 5.588 & 2.230 & 0.750 & 5.360 & 0.281 & 0.150 & 0.323 & 0.423 & 0.244 & 0.797 & 0.224 & 0.200 & 0.313 & 0.651 \\
\quad No text score & 19.4\% & 123.31 & 500.26 & 0.735 & 5.910 & 2.227 & 0.765 & 5.359 & 0.281 & 0.150 & 0.323 & 0.424 & 0.245 & 0.797 & 0.225 & 0.201 & 0.313 & 0.642 \\
\quad Row-wise queries & 19.4\% & 123.44 & 494.41 & 0.745 & 5.663 & 2.239 & 0.765 & 5.356 & 0.280 & 0.149 & 0.323 & 0.423 & 0.244 & 0.796 & 0.224 & 0.200 & 0.313 & 0.647 \\
\bottomrule
\end{tabular}
\end{table*}

\section{Comprehensive Quantitative Evaluation}
\label{supp:quality}

This section asks whether the speedup preserves each aspect of joint generation.
We report the all JavisBench-mini comparison, all VBench dimensions and totals, and face-track SyncNet confidence. 

\subsection{Full JavisBench-mini Results}
\label{supp:javis}

We evaluate all 1,000 JavisBench-mini prompts~\cite{javisdit} with seed $2026+i$ for prompt $i$. The official pipeline evaluates the first four seconds, resizes video to $426\times240$ at 24 FPS, and converts audio to 16 kHz mono. We retain all 16 metrics of the official toolkit at their official scales. The toolkit computes visual and motion quality with VideoReward~\cite{videoreward}, audio quality as the mean of the four Audiobox Aesthetics axes~\cite{audiobox_aes}, and DeSync with Synchformer~\cite{synchformer}. FVD is reported to two decimal places and the remaining metrics to three. Bold and underlined entries in Table~\ref{tab:main} mark the best and second-best of the six accelerated methods, and ties at the displayed precision are broken by unrounded scores.

Table~\ref{supp:tab:javis} lists the mean runtime and all 16 metrics for every method. \method reduces the mean runtime from 216.60 to 122.57 seconds, a $1.767\times$ acceleration, with JavisScore 0.201 against 0.200 for Dense H3 and FVD 490.60 against 496.24. Motion quality is 0.774 against 0.804, and DeSync is 0.639 against 0.595.

\method has the highest TV-IB, CLIP, and CLAP among all methods, at 0.280, 0.323, and 0.424, and the lowest KVD and FAD, at 0.684 and 5.636. EasyCache takes 194.41 seconds and reaches motion quality of 0.862, but its audio quality is 5.105 against 5.393 for Dense H3 and its JavisScore is 0.174. Only the audio and audio-visual metric families expose this cost of step caching.

\subsection{Detailed VBench Dimension Scores}
\label{supp:vbench}

VBench evaluation uses all 944 official prompts and all 16 dimensions~\cite{vbench}. For temporal flickering, each prompt produces up to 25 candidate videos. RAFT screening retains the first static video, and a prompt with no passing candidate is excluded from that dimension. Evaluation uses the first four seconds, comprising 96 frames, with the official normalization and aggregation formulas. The official toolkit forms the Quality score from subject consistency, background consistency, temporal flickering, motion smoothness, dynamic degree, aesthetic quality, and imaging quality, and the Semantic score from object class, multiple objects, human action, color, spatial relationship, scene, appearance style, temporal style, and overall consistency. Total weights Quality four to one against Semantic. Table~\ref{tab:vbench} abbreviates the 16 dimensions in this order.

Table~\ref{supp:tab:vbench-groups} lists every dimension and aggregate score.

\method reaches 82.21\% Total against 80.74\% for Dense H3, with Quality of 85.37\% against 85.27\% and Semantic of 69.58\% against 62.62\%. The gain concentrates in object class, multiple objects, spatial relationship, and scene, while subject consistency and motion smoothness stay within one point of Dense H3.

\begin{table*}[t]
\centering
\footnotesize
\setlength{\tabcolsep}{2.02pt}
\caption{\textbf{Ablation on the routing refresh frequency on JavisBench-mini.} We compare refreshing the routed blocks in every layer and step against sparser refresh schedules.
The rows follow Table~\ref{tab:ablation_refresh}. Routes is the number of routing refreshes per video, and Time is the mean end-to-end time in seconds.
Although sharing routes across adjacent steps or layers slightly decreases latency, it incurs distinct penalties on visual quality, motion quality, FAD, and synchrony, validating our per-layer, per-step refresh strategy.
$\uparrow$ means higher is better, and $\downarrow$ means lower is better.}
\label{supp:tab:refresh}
\begin{tabular}{l*{18}{c}}
\toprule
&  &  & \multicolumn{6}{c}{AV quality} & \multicolumn{4}{c}{Text consistency} & \multicolumn{3}{c}{AV consistency} & \multicolumn{3}{c}{AV synchrony} \\
\cmidrule(lr){4-9}\cmidrule(lr){10-13}\cmidrule(lr){14-16}\cmidrule(lr){17-19}
Refresh schedule & \rothead{Routes} & \rothead{Time\downar} & \rothead{FVD\downar} & \rothead{KVD\downar} & \rothead{FAD\downar} & \rothead{Visual\upar} & \rothead{Motion\upar} & \rothead{Audio\upar} & \rothead{TV-IB\upar} & \rothead{TA-IB\upar} & \rothead{CLIP\upar} & \rothead{CLAP\upar} & \rothead{AV-IB\upar} & \rothead{CAVP\upar} & \rothead{AVHScore\upar} & \rothead{JavisScore\upar} & \rothead{AV-Align\upar} & \rothead{DeSync\downar} \\
\midrule
\rowcolor{oursrow} \method & 2,450 & 122.57 & 490.60 & 0.684 & 5.636 & 2.232 & 0.774 & 5.363 & 0.280 & 0.152 & 0.323 & 0.424 & 0.244 & 0.796 & 0.224 & 0.201 & 0.312 & 0.639 \\
Every 2 steps & 1,250 & 120.78 & 487.36 & 0.655 & 5.709 & 2.217 & 0.754 & 5.359 & 0.281 & 0.151 & 0.323 & 0.423 & 0.246 & 0.796 & 0.227 & 0.202 & 0.314 & 0.642 \\
Every 5 steps & 500 & 120.49 & 491.54 & 0.672 & 5.674 & 2.224 & 0.764 & 5.359 & 0.281 & 0.151 & 0.323 & 0.422 & 0.245 & 0.796 & 0.226 & 0.201 & 0.313 & 0.666 \\
Shared by 2 layers & 1,225 & 121.55 & 496.90 & 0.690 & 5.885 & 2.222 & 0.763 & 5.366 & 0.280 & 0.150 & 0.323 & 0.422 & 0.245 & 0.796 & 0.226 & 0.201 & 0.319 & 0.674 \\
\bottomrule
\end{tabular}
\end{table*}

\begin{table*}[t]
\centering
\footnotesize
\setlength{\tabcolsep}{2.40pt}
\caption{\textbf{Comprehensive metrics for cross-modal attention dependencies on JavisBench-mini.} We isolate each direction of the attention between audio and video by removing it one at a time. Audio queries w/o video keys is compared with \method, and Video queries w/o audio keys is compared with No audio score, which uses the same routing weights. Either cut sharply worsens DeSync, showing that audio-visual synchrony requires attention in both directions. Time is the mean end-to-end time in seconds. $\uparrow$ means higher is better, and $\downarrow$ means lower is better.}
\label{supp:tab:crossmodal}
\begin{tabular}{l*{17}{c}}
\toprule
& & \multicolumn{6}{c}{AV quality} & \multicolumn{4}{c}{Text consistency} & \multicolumn{3}{c}{AV consistency} & \multicolumn{3}{c}{AV synchrony} \\
\cmidrule(lr){3-8}\cmidrule(lr){9-12}\cmidrule(lr){13-15}\cmidrule(lr){16-18}
Configuration & \rothead{Time\downar} & \rothead{FVD\downar} & \rothead{KVD\downar} & \rothead{FAD\downar} & \rothead{Visual\upar} & \rothead{Motion\upar} & \rothead{Audio\upar} & \rothead{TV-IB\upar} & \rothead{TA-IB\upar} & \rothead{CLIP\upar} & \rothead{CLAP\upar} & \rothead{AV-IB\upar} & \rothead{CAVP\upar} & \rothead{AVHScore\upar} & \rothead{JavisScore\upar} & \rothead{AV-Align\upar} & \rothead{DeSync\downar} \\
\midrule
\rowcolor{oursrow} \method & 122.57 & 490.60 & 0.684 & 5.636 & 2.232 & 0.774 & 5.363 & 0.280 & 0.152 & 0.323 & 0.424 & 0.244 & 0.796 & 0.224 & 0.201 & 0.312 & 0.639 \\
Audio queries w/o video keys & 122.86 & 488.52 & 0.680 & 6.129 & 2.237 & 0.787 & 5.336 & 0.280 & 0.144 & 0.324 & 0.391 & 0.222 & 0.795 & 0.204 & 0.180 & 0.318 & 0.827 \\
\midrule
No audio score & 122.65 & 500.35 & 0.773 & 5.588 & 2.230 & 0.750 & 5.360 & 0.281 & 0.150 & 0.323 & 0.423 & 0.244 & 0.797 & 0.224 & 0.200 & 0.313 & 0.651 \\
Video queries w/o audio keys & 120.17 & 485.45 & 0.658 & 5.417 & 2.219 & 0.784 & 5.373 & 0.280 & 0.148 & 0.323 & 0.424 & 0.240 & 0.796 & 0.219 & 0.196 & 0.311 & 0.819 \\
\bottomrule
\end{tabular}
\end{table*}

\subsection{Lip-Synchronization Confidence}
\label{supp:syncnet}

We run the official SyncNet pipeline~\cite{syncnet} over all generated JavisBench-mini videos. Videos are converted to 25 FPS and split by shot. S3FD detects faces, and tracks longer than 100 frames are retained. If a video has multiple tracks, its score is the highest track confidence.
Valid face detections are available for 178 Dense H3 videos and 177 \method videos, with 148 paired samples detected in both methods for the paired comparison.

Table~\ref{supp:tab:syncnet} reports the audio-permutation control, the method comparison, and the two cross-modal cuts of Sec.~\ref{supp:crossmodal}. The audio-permutation control replaces each Dense H3 video's audio with that of the next video. Mean confidence falls by 1.131 after replacement. Dense H3 and \method reach confidences of 1.602 and 1.506, a paired difference of $-0.095$. The share of tracks within one frame of sync is 47.3\% for Dense H3 and 45.9\% for \method, with an exact McNemar $p$ of 0.87. For the control, the in-sync share falls by 18.0 percentage points, with $p<0.001$. The permutation control establishes the sensitivity of the score to mismatched audio, while the paired comparison measures the method on detected speech-face tracks.

\subsection{Full-Clip Temporal Consistency}
\label{supp:full-clip}

To evaluate temporal consistency across the full 10.125-second clips, we use Synchformer's 4.8-second window to evaluate an early segment (0--4.8 s) and a late segment (5.3--10.1 s). We pair all 1,000 prompts with the same seeds across methods and compute DeSync, Motion, and Visual separately for each segment using the same JavisBench evaluators and settings. Each segment uses 14 Synchformer clips without padding. These segment scores follow a different evaluation window from the standard first-four-second results and should be compared within the same protocol.

\begin{table*}[t]
\centering
\small
\setlength{\tabcolsep}{5pt}
\renewcommand{\thetable}{A4b}
\renewcommand{\theHtable}{appendix.4b}
\caption{Early (0--4.8 s) vs.\ late (5.3--10.1 s) segment evaluation on JavisBench-mini.}
\label{supp:tab:full-clip}
\addtocounter{table}{-1}
\begin{tabular*}{\textwidth}{@{\extracolsep{\fill}}lrrrrrr@{}}
\toprule
& \multicolumn{3}{c}{Early (0--4.8 s)} & \multicolumn{3}{c}{Late (5.3--10.1 s)} \\
\cmidrule(lr){2-4}\cmidrule(lr){5-7}
Method & DeSync\downar & Motion\upar & Visual\upar & DeSync\downar & Motion\upar & Visual\upar \\
\midrule
Dense H3 & 0.787 & 0.793 & 2.418 & 0.774 & 0.806 & 2.378 \\
\rowcolor{oursrow} \method & 0.808 & 0.754 & 2.362 & 0.801 & 0.776 & 2.354 \\
w/o stripe & 0.971 & 0.504 & 2.174 & 0.958 & 0.478 & 2.065 \\
w/ temporal subsampling & 0.841 & 0.781 & 2.348 & 0.840 & 0.779 & 2.326 \\
\bottomrule
\end{tabular*}
\end{table*}

Table~\ref{supp:tab:full-clip} compares Dense H3, \method, w/o stripe, and w/ temporal subsampling across the two segments. Relative to Dense H3, \method's DeSync difference is $+0.021$ in the early segment and $+0.027$ in the late segment. We detect no significant widening of \method's gaps relative to Dense H3 in the late segment for any of the three metrics.

Without temporal stripes, the gaps in Motion and Visual relative to Dense H3 widen significantly in the late segment. The original temporal-subsampling variant has significantly worse DeSync than Dense H3 in both segments, with paired differences of $+0.054$ and $+0.066$, respectively. These results support the role of continuous temporal stripes in maintaining long-range consistency into the latter half of the 10-second clips.

\section{Additional Ablation Studies}
\label{supp:ablations}

The design ablations test which components of the key set carry temporal continuity and which add spatial context. All comparisons are paired over the same 1,000 prompts. Every configuration uses all 1,000 JavisBench-mini prompts with the default seeds and evaluation pipeline, and each row changes one factor from the default. 

\begin{figure}[t]
\centering
\includegraphics[width=\columnwidth]{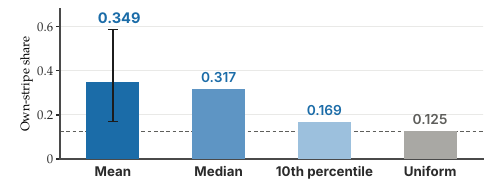}
\caption{\textbf{Distribution of distant attention share allocated to the query's own spatial stripe.} The error bar on the mean denotes the 10th to 90th percentile range. Even the 10th percentile value of 0.169 remains above the uniform baseline of 0.125 marked by the dashed line.}
\label{supp:fig:stripe_share}
\end{figure}

\begin{figure}[t]
\centering
\includegraphics[width=\columnwidth]{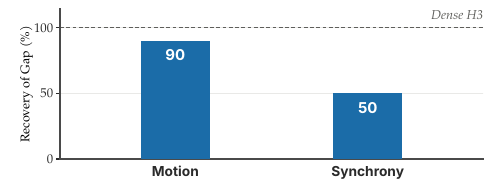}
\caption{\textbf{Recovery of temporal subsampling.} Temporal subsampling recovers 90\% of the motion-quality gap between w/o stripe and Dense H3 but only 50\% of the DeSync gap. The dashed line marks full recovery to Dense H3.}
\label{supp:fig:subsampling}
\end{figure}

\begin{figure*}[t]
\centering
\includegraphics{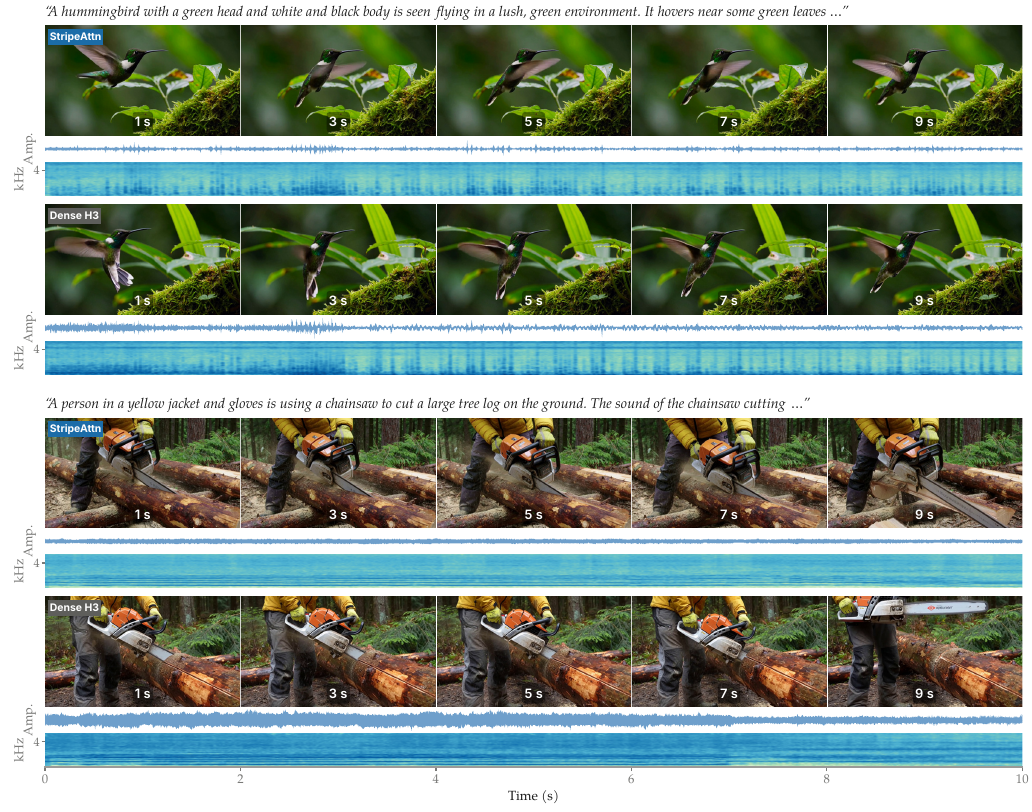}
\caption{\textbf{Audio-video alignment on JavisBench-mini.} Frames are taken at seconds 1, 3, 5, 7, and 9. Each case displays frames matched with audio waveforms and mel-spectrograms.}
\label{supp:fig:qual_sync}
\end{figure*}

\begin{figure*}[t]
\centering
\includegraphics{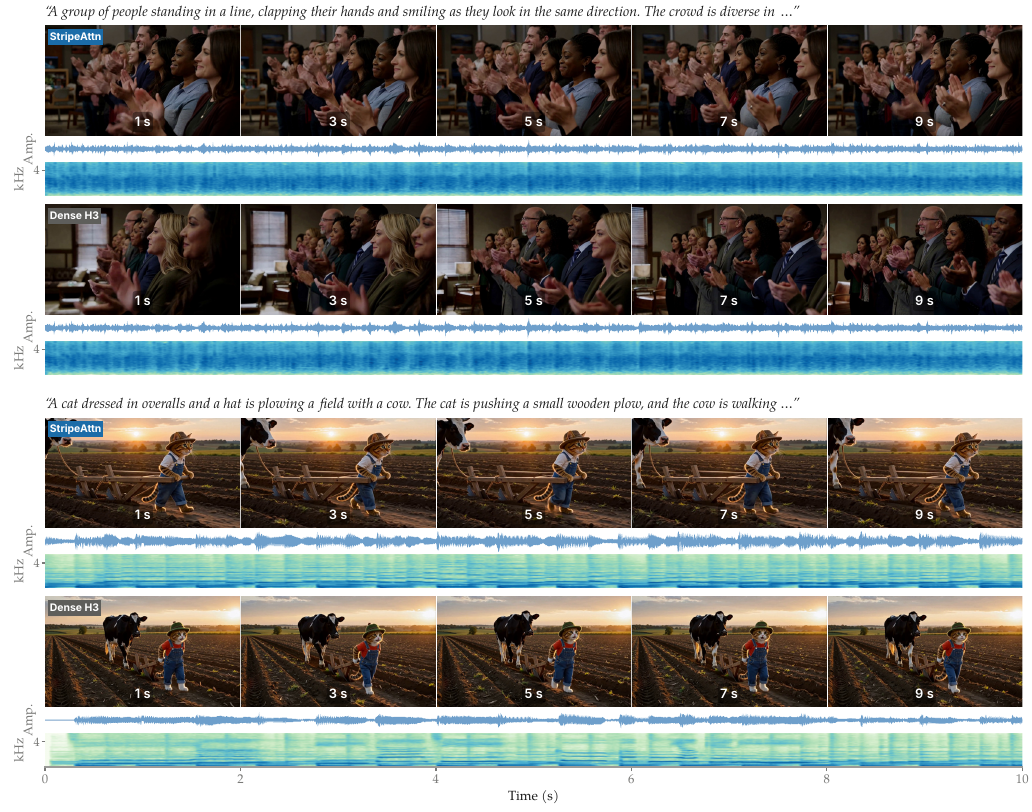}
\caption{\textbf{More audio-video alignment results on JavisBench-mini.} Frames are taken at seconds 1, 3, 5, 7, and 9. Each case displays frames matched with audio waveforms and mel-spectrograms.}
\label{supp:fig:qual_sync2}
\end{figure*}

\subsection{Temporal Stripes and the Local Window}
\label{supp:coverage}

Removing temporal stripes leaves the local window and routed blocks, which is the w/o stripe variant. Temporal subsampling keeps complete stripes within four latent frames and reads stripes only from 24 uniformly spaced shared keyframes beyond that distance. Removing the local window retains the current frame, the stripes, and the routed blocks.

The recovery measure compares each configuration with the gap between Dense H3 and w/o stripe. For any reported metric $z$, it is
\begin{equation}
\operatorname{Recovery}(z)=\frac{z-z_{\mathrm{w/o\,stripe}}}{z_{\mathrm{Dense\,H3}}-z_{\mathrm{w/o\,stripe}}}.
\label{supp:eq:recovery}
\end{equation}
The denominator follows each metric's direction, so the expression applies to both motion quality and DeSync.
Table~\ref{supp:tab:support} reports all metrics, and Fig.~\ref{supp:fig:subsampling} plots the recovery of temporal subsampling.

Continuous temporal stripes recover 88\% of the motion-quality gap and 79\% of the DeSync gap. Temporal subsampling recovers 90\% of motion quality but only 50\% of DeSync. Its motion quality of 0.779 and JavisScore of 0.199 coexist with DeSync of 0.698, against 0.639 for continuous temporal stripes. Temporal subsampling preserves the motion score but not synchrony.

To test whether the benefit comes from stripe structure beyond the number of retained connections, we remove temporal stripes while retaining the $\pm1$-frame local window and 45 routed blocks, and uniformly sample additional remote blocks from the remaining blocks at each refresh. This gives 19.43\% average video-key coverage. The w/ random remote blocks variant takes 117.92 seconds and recovers much of the Motion lost without stripes. However, its Visual quality is 2.124 vs.\ 2.232 for \method, DeSync is 0.708 vs.\ 0.639, and JavisScore is 0.195 vs.\ 0.201 (Table~\ref{supp:tab:support}). Paired per-sample re-evaluation under a common pipeline shows significant differences of $-0.108$, $+0.066$, and $-0.004$, respectively; these differences use the re-evaluated reference rather than subtraction from the main-paper means shown in the table. FVD is also numerically worse (512.87 vs.\ 490.60). These results support the contribution of spatially aligned temporal stripes beyond remote-key count alone.

The local window plays a different role. Removing it reduces motion quality from 0.774 to 0.724 and visual quality from 2.232 to 2.173, while DeSync is 0.608, close to both the default and Dense H3. Continuous temporal stripes carry the long-range reference, and neighboring frames supply the local context needed for motion across stripe boundaries.

The warmup ablations replace the first two or five sparse steps with dense attention, and Table~\ref{supp:tab:support} lists both variants.
Runtime rises from 122.57 seconds to 126.14 or 132.30 seconds.
Motion quality, JavisScore, and DeSync stay close to the sparse schedule from the first step, while text consistency declines.
With two and five dense steps, CLIP falls to 0.321 and 0.319 and TA-IB to 0.148 in both cases, and TV-IB falls to 0.276 with five dense steps.
The stripes supply temporal structure from the first step, so \method stays sparse for all 49 steps.

\begin{figure*}[t]
\centering
\includegraphics{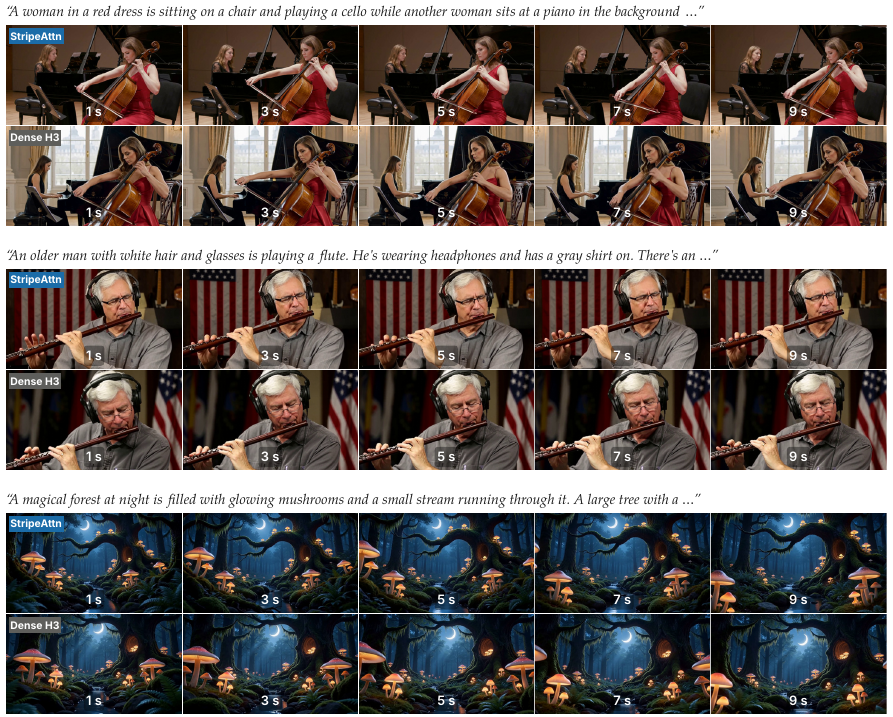}
\caption{\textbf{Visual results on JavisBench-mini.} Each video shows frames at seconds 1, 3, 5, 7, and 9.}
\label{supp:fig:qual_visual}
\end{figure*}

\subsection{Multimodal Routing}
\label{supp:budget}

Table~\ref{supp:tab:routing} lists every metric for the budget and selection-rule variants. The 0\% budget variant disables routing and reads only the local window and temporal stripes. Budget variants use 2\%, 6\%, and 8\% routed blocks, corresponding to 22, 68, and 90 blocks, with the same anchor fraction $\alpha=25\%$. The default 4\% setting uses 12 anchors and 33 top-ranked blocks.

The 0\% budget reduces the video-key fraction to 16.1\% and motion quality to 0.715. The 2\% and 4\% budgets reach 0.744 and 0.774. Budgets of 6\% and 8\% give 0.771 and 0.776 while increasing runtime to 125.23 and 127.70 seconds. 4\% is the smallest budget at which motion quality reaches its plateau.

Uniform blocks replaces all routed blocks with uniform selection. Weight ablations retain the default key sets and use audio/text/video weights of $0/0.5/0.5$ without audio and $0.5/0/0.5$ without text. The default weights are $0.4/0.3/0.3$.

The default routing rule improves motion quality over uniform blocks, from 0.751 to 0.774. Replacing content routing with uniform blocks reduces motion quality by 0.023, whereas w/o stripe, which removes the stripes, reduces it by 0.227, about ten times more. The default and the two weight variants keep motion quality between 0.750 and 0.774 and DeSync between 0.639 and 0.651, and the default weights are set without search. With temporal coverage fixed by the stripes, the exact routing rule matters little.

To test whether the 64-token routing blocks crossing spatial-row boundaries affect accuracy, we evaluate Row-wise queries, which averages video queries strictly within each 42-token spatial row.
Paired re-evaluation under a common pipeline detects no statistically significant differences in the per-sample metrics, while latency increases by about 0.9 seconds (123.44 vs.\ 122.57 seconds).
These results show that routing is insensitive to how queries are grouped, so we retain the default 64-token blocks for their lower latency.

\subsection{Routing Refresh Frequency}
\label{supp:refresh}

The refresh ablation evaluates all 1,000 JavisBench-mini prompts with the default seeds, evaluation pipeline, key sets, and routing budget.
It compares routing in every layer and step with routing every two steps, routing every five steps, and one route shared by each adjacent pair of layers.
Table~\ref{supp:tab:refresh} gives all route counts, runtimes, and 16 metrics.

Refreshing every two or five steps or sharing routes across adjacent layer pairs reduces runtime to between 120.49 and 121.55 seconds.
These savings cost quality.
Motion quality falls from 0.774 to between 0.754 and 0.764, and refreshing every five steps or sharing routes across layers worsens DeSync to 0.666 and 0.674.
All sparser schedules also lower visual quality from 2.232 to between 2.217 and 2.224 and raise FAD from 5.636 to between 5.674 and 5.885.
Attention patterns change across layers and denoising steps, so the default refreshes every layer and step.

\subsection{Cross-Modal Attention}
\label{supp:crossmodal}

\method sparsifies only attention among video tokens. Two configurations each cut one direction of the direct attention between audio and video and keep every other setting fixed. Text queries still read all keys and every query still reads the text keys, so text can relay information between the two modalities. The first stops audio queries from reading video keys, which removes the influence of video on audio, and is compared with \method. The second stops video queries from reading audio keys, which removes the influence of audio on video. This cut also requires routing weights of 0, 0.5, and 0.5 for audio, text, and video. The routed blocks decide which video keys every video query reads, so scores computed from audio queries would carry audio information into the video stream through block selection and reopen the path the cut is meant to close. The second cut is therefore compared with No audio score, which uses the same weights. Table~\ref{supp:tab:crossmodal} reports both pairs.

Without video keys, audio loses its alignment with the picture. DeSync worsens from 0.639 to 0.827, CLAP falls from 0.424 to 0.391, AV-IB from 0.244 to 0.222, AVHScore from 0.224 to 0.204, and JavisScore from 0.201 to 0.180, while motion quality does not drop. SyncNet confidence falls by 0.357. Without audio keys, video loses its timing. DeSync worsens from 0.651 to 0.819, and SyncNet confidence falls from 1.424 to 0.400, while text consistency and video quality stay level. Cross-modal attention therefore carries audio-visual synchrony, and \method keeps it exact.

\section{Mechanism Analysis}
\label{supp:mechanism}

\subsection{Temporal Probes Setup in Dense H3}
\label{supp:probes}

The probes run Dense H3 on JavisBench-mini prompts and record video-attention distributions and the temporal variation of current-layer audio representations at eleven layers, $0,5,10,15,20,25,30,35,40,45,49$, and nine steps, $0,4,8,12,16,24,32,40,48$, without altering computation or outputs.
Correlations are statistical averages over prompts and layers.

The local window and temporal stripes receive 53.6\% of video-attention mass. Far-stripe attention, which Sec.~\ref{sec:method_prelim} calls distant attention, refers to video attention on the matching spatial stripe more than four latent frames away. This region receives 21.0\% of video-attention mass. Its per-frame distribution has Spearman rank correlation $-0.05$ with the corresponding audio temporal variation. Selecting shared keyframes, one third of the distant frames, by audio, uniform spacing, or random selection captures 33.1\%, 33.0\%, or 33.3\% of far-stripe attention. A post-hoc oracle selecting the best keyframes of the same number captures 40.9\% (Fig.~\ref{fig:audio_probe}b).
 Distant attention therefore persists across all frames and does not concentrate at frames chosen by audio.

Audio temporal structure also forms only after the early steps.
The rank correlation between current-layer audio temporal variation and its value at step 48 is 0.21, 0.25, 0.36, and 0.68 at steps 0, 12, 24, and 40 (Fig.~\ref{fig:audio_probe}a).

Fig.~\ref{fig:stripe_probe} measures how video attention to a distant frame spreads over that frame. Each latent frame splits into eight row bands of 126 tokens, the size of a query stripe, so a uniform spread gives each band one eighth of the frame's attention. The band that holds the query's own stripe receives 0.45 of this attention at a distance of 0.25 seconds and still 0.34 at ten seconds, 3.6 and 2.7 times the uniform share. The decline flattens after about three seconds, so the concentration persists over the whole clip rather than fading with distance.

\subsection{Statistical Robustness of Stripe Attention}
\label{supp:stripe_stats}

A mean concentration could come from a few queries that attend sharply while most spread their attention evenly. Fig.~\ref{supp:fig:stripe_share} rules this out at a distance of about eight seconds. Measurements are taken from Dense H3 at an 8-second temporal distance. The query's own stripe receives a mean share of 0.349, 2.8 times the uniform share of 0.125, and a median share of 0.317. Even the 10th percentile, 0.169, exceeds the uniform share, so at least nine in ten query and frame pairs concentrate their attention on the matching stripe. Temporal stripes that read the matching stripe of every frame therefore keep the region where Dense H3 already places most of its distant attention.

\section{Additional Qualitative Results}
\label{supp:qualitative}

This section extends Fig.~\ref{fig:visualization} with videos that \method and Dense H3 generate from the same prompt and seed. Each video shows frames at seconds 1, 3, 5, 7, and 9, and \method appears above Dense H3 for every prompt.

\subsection{Audio-Video Alignment on JavisBench-mini}
\label{supp:qual_sync}

Figs.~\ref{supp:fig:qual_sync} and~\ref{supp:fig:qual_sync2} show videos in which the sound of \method stays in step with the visible action. In Fig.~\ref{supp:fig:qual_sync}, a hummingbird hovers near mossy leaves with the buzz of its rapidly flapping wings, and a person in a yellow jacket cuts a log with a whirring chainsaw. In Fig.~\ref{supp:fig:qual_sync2}, a line of people claps their hands with continuous applause, and a cat in overalls plows a field with a cow as music plays. The waveform and mel spectrogram span the whole clip, and each frame sits at the center of its second.

\subsection{Visual Results on JavisBench-mini}
\label{supp:qual_visual}

Fig.~\ref{supp:fig:qual_visual} shows videos in which \method generates sharp frames and rich motion. A woman in a red dress plays the cello while another woman accompanies her on the piano, an older man in headphones plays the flute in front of an American flag, and glowing mushrooms line a stream in a forest at night. In each clip, the subject and the background stay consistent from the first to the ninth second.

\subsection{Results on VBench}
\label{supp:qual_vbench}

\begin{figure*}[p]
\centering
\includegraphics{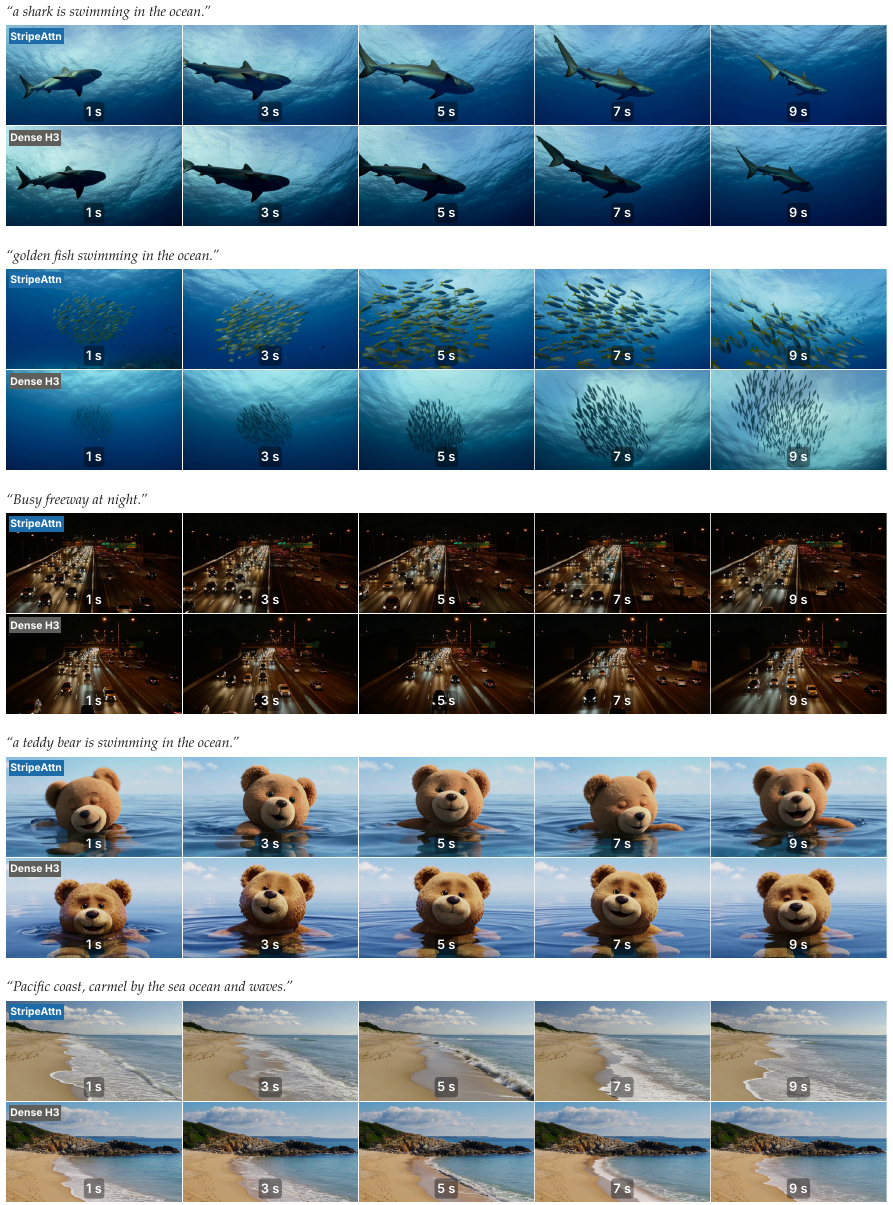}
\caption{\textbf{Qualitative comparison on VBench.} Each video shows frames at seconds 1, 3, 5, 7, and 9.}
\label{supp:fig:qual_vbench}
\end{figure*}

Fig.~\ref{supp:fig:qual_vbench} shows VBench prompts from the overall consistency, aesthetic quality, and imaging quality dimensions. \method follows each prompt. A shark swims below the sunlit surface, a school of golden fish crosses open water, traffic streams along a freeway at night, a teddy bear swims in the ocean, and waves wash onto a sandy coast.

\end{document}